%% file: main.tex
\documentclass[a4paper,11pt]{article}
\usepackage{jheppub}
\usepackage{makecell}
\usepackage{amsmath,amssymb,booktabs,tabularx,array}
\usepackage[section]{placeins}

\newsavebox{\FigurePanelGraphicBox}
\newcommand{\FigurePanelLabel}[3]{%
  \rlap{\hspace*{#1\wd\FigurePanelGraphicBox}%
    \raisebox{#2\ht\FigurePanelGraphicBox}[0pt][0pt]{%
      \normalfont\fontsize{9}{11}\selectfont(#3)}}%
}
\newcommand{\FigureWithPanelLabels}[3][]{%
  \begingroup
  \sbox{\FigurePanelGraphicBox}{\includegraphics[#1]{#2}}%
  \leavevmode
  \rlap{\usebox{\FigurePanelGraphicBox}}%
  #3\phantom{\usebox{\FigurePanelGraphicBox}}%
  \endgroup
}

\newcommand{\CE}[1]{C_{E,#1}}
\newcommand{\GMthree}{\mathrm{GM}^{(3)}}
\newcommand{\CGM}[1]{C_{\mathrm{GM},#1}}

\newcommand{\IR}{\mathrm{IR}}
\newcommand{\UV}{\mathrm{UV}}
\newcommand{\dd}{\mathrm d}
\newcommand{\shat}{\widehat S}
\newcommand{\ehat}[1]{\widehat E_{W,#1}}
\newcommand{\GMhat}{\widehat{\mathrm{GM}}^{(3)}}

\graphicspath{{Figures/}}
\usepackage[dvipsnames]{xcolor}
\arxivnumber{}
\title{\boldmath Universality and anisotropy of long-distance holographic entanglement in the holographic Weyl--$Z_2$ semimetal}

\author[a,b]{Xiantong Chen,}
\author[a,b]{Xuanting Ji,}
\author[a]{Wen-Peng Li,}
\author[b]{Ya-Wen Sun,}
\author[a]{Yuandong Wang}
\affiliation[a]{Department of Applied Physics, College of Science, \\
    China Agricultural University, Beijing 100083, China    
}
\affiliation[b]{
    School of Physical Sciences,\\ 
    University of Chinese Academy of Sciences, Beijing 100049, China
}

\emailAdd{{chenxiantong23@mails.ucas.ac.cn}, {jixuanting@cau.edu.cn},{liwenpengsci@cau.edu.cn}, {yawen.sun@ucas.ac.cn},{ydwang@cau.edu.cn}}

\begin{abstract}{
We investigate how universal low-energy physics constrains the spatial organization of quantum entanglement at large distances. We address this question in the holographic Weyl--$Z_2$ semimetal, where two topological sectors provide independently tunable sources of spatial anisotropy. For the strip
$c$-function, entanglement wedge cross section and tripartite genuine
multi-entropy, we find that in locally AdS IR geometries the geometric
mean of the leading coefficients along the three principal spatial
directions depends only on the IR AdS radius at fixed partition shape
and normalization, although the individual coefficients retain the
influence of anisotropy at shorter length scales. At anisotropic
critical points, a weighted combination of these coefficients determines
the logarithmic growth rate of the bulk spatial volume with proper
radial distance. Tuning the two topological sectors redistributes
long-distance entanglement among spatial directions while preserving
the geometric mean within a noncritical phase. This redistribution
can occur even at fixed values of both anomalous Hall responses.
Our results show how long-distance bipartite and multipartite
entanglement can obey common universal geometric relations while
retaining information about physics at shorter length scales that
is not fixed by anomalous Hall transport.
}

\end{abstract}

\begin{document}
\raggedbottom
\setlength{\parskip}{0pt}
\setlength{\parindent}{2em}
\maketitle
\flushbottom
\clearpage
\definecolor{revisionorange}{RGB}{230,126,34}
\newcommand{\rev}[1]{\textcolor{revisionorange}{#1}}
\newcommand{\blue}[1]{\textcolor{blue}{#1}}
\input{Sections/Section1}
\input{Sections/Section2}
\input{Sections/Section3}
\input{Sections/Section4}
\input{Sections/Section5}
\subsection*{Acknowledgments}
We thank Xin-Xiang Ju, Karl Landsteiner, Bo-Hao Liu, Yan Liu, Wen-Bin Pan, Xin-Meng Wu, Bo-Yu Xu, Jun-Yuan Zeng and Yang Zhao for helpful discussions. We acknowledge the use of AI tools for assistance with analytical and numerical calculations, code development, and manuscript preparation. The research questions and physical interpretation of the results are the authors' own. The authors have carefully checked the calculation procedures and verified the results. The authors take full responsibility for the content of this work. This work was supported by the National Natural Science Foundation of China (Grant Nos. 12405078, 12575068). 

\input{Appendices}

\bibliographystyle{JHEP}
\bibliography{biblio}
\end{document}

%% file: Sections/Section1.tex
\section{Introduction}

One of the most profound aspects of holography is the connection between quantum entanglement and spacetime geometry \cite{Maldacena1999,Gubser1998,Witten1998,HuhPark2026}. For static states, at leading order in semiclassical gravity, the entanglement entropy of a spatial region in the boundary theory is proportional to the area of a minimal surface in the bulk \cite{RT2006,RyuTakayanagi2006Aspects}. A number of quantities characterizing correlations among two or more spatial regions \cite{Ju2023,Ju2024UpperBound,Ju2025,BasakMalvimatYoon2026,Ahn2025LatentEntropy} also admit geometric descriptions in terms of extremal surfaces or networks \cite{Takayanagi2018,Nguyen2018,Dutta2021,Gadde2022,Iizuka2025,BasuWenXu2026,Balasubramanian2026GHZ,Jiang2025GHZ}. These geometric descriptions are particularly useful for studying quantum entanglement at different length scales, since the extremal surfaces associated with larger spatial regions generally extend deeper into the bulk and become increasingly sensitive to the IR geometry \cite{Ju2026}. Along isotropic holographic renormalization group (RG) flows between conformal fixed points, the entropic $c$-function approaches values characteristic of the UV and IR fixed points at small and large length scales, respectively \cite{MyersSingh2012,LiuMezei2014,Nishioka2018}. The relation between entanglement at a given real-space distance and the bulk geometry has also been studied using the conditional mutual information \cite{Ji2025Geometry,Ju2024}. More recently, the scaling laws of long-distance multipartite entanglement in holographic gapless systems, as well as its dependence on the orientation of the regions in holographic topological semimetals, have been related to the properties of the IR geometry \cite{Chen:2026rew,Chen2026Nodal,Chen2026}.

The relation between long-distance entanglement and the IR geometry becomes particularly interesting in holographic systems with spatial anisotropy \cite{LiuNiuWu2019,ChuGiataganas2020}. Even when the IR geometry is locally AdS, the relative spatial scales in the IR depend on the geometry connecting the UV and the IR. Consequently, boundary strips of the same physical size but with different orientations can have different effective widths and transverse areas in the locally isotropic IR coordinates. Their entanglement can therefore exhibit the same long-distance scaling behavior with different leading coefficients that retain the influence of anisotropy at shorter and intermediate length scales.

One of the characteristic features of universality in quantum many-body physics is that individually nonuniversal quantities can satisfy universal relations. This motivates us to investigate whether such relations exist among the long-distance entanglement coefficients along different spatial directions. Such relations would reveal how universal IR physics constrains the spatial distribution of entanglement, even when its relative strengths along different directions depend on physics at shorter length scales.

Holographic topological semimetals provide a natural setting for exploring these questions, since the spatial anisotropy associated with their topological sectors can be controlled by tuning the boundary sources. In a Weyl semimetal with broken time-reversal symmetry, for instance, the separation of Weyl nodes of opposite chirality in momentum space defines a preferred spatial axis and is related to the intrinsic anomalous Hall response \cite{Wan2011,Zyuzin2012,Burkov2014,Nagaosa2010,Armitage2018}. The holographic Weyl semimetal realizes a topological quantum phase transition at strong coupling through the competition between a scalar source and an axial source \cite{LandsteinerLiu2016,Landsteiner2016,Landsteiner2020Review}, and entanglement among boundary regions has been shown to be sensitive to such transitions \cite{Baggioli2021c,Baggioli2023,Chen2026Nodal,Chen2026}. Of particular interest in the present work is the holographic Weyl--$Z_2$ semimetal \cite{Ji2021,Chen2025Invariant}, in which two topological sectors with distinct preferred spatial axes coexist. The topological properties of the two sectors can be tuned separately by varying their respective boundary source ratios, while both sectors backreact on the same bulk geometry. Thus, tuning one sector can change the entanglement along several spatial directions and also affect the physical responses of the other sector. The model admits several noncritical phases with locally AdS IR geometries, as well as critical solutions with anisotropic spatial scaling. It allows us to study how the two sectors jointly determine the relative strengths of long-distance entanglement along different spatial directions, both within a phase with fixed local IR geometry and across topological phase transitions.

In this work, we study bipartite and multipartite entanglement in the holographic Weyl--$Z_2$ semimetal through the holographic $c$-function for a strip, the entanglement wedge cross section (EWCS) for two separated strips \cite{Takayanagi2018,Nguyen2018,Dutta2021}, and the tripartite genuine multi-entropy $\mathrm{GM}^{(3)}$ for two adjacent strips and their complement \cite{Gadde2022,Iizuka2025,Chen2026Nodal}. By varying the orientation of the strips, we investigate how these entanglement quantities depend on the spatial direction and whether the same geometric relations hold for these different partitions. To understand their long-distance behavior, we first derive the scaling laws and leading coefficients of these quantities in general homogeneous spatial scaling geometries. The IR spatial scaling exponents determine the powers of the length scales in these quantities, while the leading coefficients also depend on the relative spatial scales acquired along the flow from the UV to the IR. For locally AdS IR geometries, we find that this latter dependence cancels in the geometric mean of the leading coefficients of each entanglement quantity along the three principal spatial directions. For fixed partition shape and normalization, the geometric mean depends only on the IR AdS radius. At anisotropic critical points, we generalize this relation to a weighted combination of the coefficients, which determines the logarithmic growth rate of the bulk spatial volume with respect to proper radial distance.

We then use these analytic results to study how tuning the two topological sectors in the holographic Weyl--$Z_2$ semimetal modifies long-distance entanglement along different spatial directions. Within a noncritical phase, the geometric mean of the leading coefficients remains fixed, so an increase in the coefficient along one direction must be accompanied by a decrease along at least one other direction. We examine how this redistribution of entanglement depends on the two boundary source ratios and how it changes across topological phase transitions. We also study the relation between the strengths of long-distance entanglement along different spatial directions and the two anomalous Hall responses. We find that a topologically trivial sector can still influence long-distance entanglement and the Hall response of the other sector. Moreover, by comparing backgrounds with the same local IR geometry and matched values of both anomalous Hall responses, we show that these Hall responses do not uniquely determine the relative strengths of long-distance entanglement along different spatial directions. Finally, we study the three entanglement quantities at finite strip widths to understand how the universal relations between them at a fixed strip orientation emerge at large distances. Our study shows how the spatial distribution of long-distance entanglement is constrained by universal IR physics while retaining information about physics at shorter length scales that is not fixed by anomalous Hall transport. Our results establish common geometric constraints on long-distance bipartite and multipartite entanglement and show that their leading coefficients retain information about the RG flow that is not fully captured by anomalous Hall transport.

The rest of the paper is organized as follows. Section~\ref{Section2} introduces the holographic model and the entanglement quantities. In Section~\ref{Section3}, we derive the relations among the long-distance entanglement coefficients and explain their geometric origin. Section~\ref{Section4} investigates long-distance entanglement and its relation to anomalous Hall transport in the holographic Weyl--$Z_2$ semimetal, as well as the behavior of the entanglement quantities at finite strip widths. We summarize our results and discuss open questions in Section~\ref{Section5}.

%% file: Sections/Section2.tex
\section{Holographic Weyl--$Z_2$ semimetals and entanglement quantities}
\label{Section2}

The Weyl--$Z_2$ semimetal is a topological semimetal
in which Weyl nodes carrying different topological charges,
associated with the Weyl and $Z_2$ sectors,
can coexist. In the holographic realization, the two
topological sectors introduce distinct preferred spatial
directions and can be tuned independently, giving rise to
separate or simultaneous topological quantum phase transitions.

Both matter sectors backreact on the same bulk geometry, which
allows us to study how the two sectors jointly affect the
entanglement of different regions in the boundary theory, both
within a given phase and across topological transitions. We first
introduce the holographic model and its anomalous Hall responses,
and then describe the strip regions and the entanglement
quantities studied in this work.

\subsection{The holographic model and independent tuning parameters}
\label{Section2.1}

We consider zero-temperature solutions of the holographic
Weyl--$Z_2$ model \cite{Ji2021}. The Weyl and $Z_2$ matter
fields each have a scalar source competing with an axial source.
The two axial sources select different spatial directions. The vector
gauge fields $V,\widehat V$ have field strengths
$F=\dd V,\widehat F=\dd\widehat V$. The axial gauge fields
$A,\widehat A$ have field strengths $F_5=\dd A$ and
$\widehat F_5=\dd\widehat A$. The two complex scalars
$\Phi_1,\Phi_2$ carry axial charges $q_1,q_2$, respectively.
We work in units where the UV AdS radius $L$ and gravitational
coupling $\kappa_5$ satisfy $L=2\kappa_5^2=1$. For static
solutions with vanishing vector gauge fields, the relevant action is
\begin{equation*}
 S=\int \dd^5x\sqrt{-g}\left[
 R+12-\frac14 F_5^2-\frac14 \widehat F_5^2
 -|D\Phi_1|^2-|\widehat D\Phi_2|^2-\mathcal V
 \right],
\end{equation*}
where $D=\nabla-iq_1 A$, $\widehat D=\nabla-iq_2\widehat A$, and
\begin{equation*}
 \mathcal V=m^2(|\Phi_1|^2+|\Phi_2|^2)
 +\frac{\lambda_1}{2}|\Phi_1|^4
 +\frac{\lambda_2}{2}|\Phi_2|^4.
\end{equation*}
We fix the bulk scalar mass and couplings to $m^2=-3$,
$q_1=q_2=1$, and $\lambda_1=\lambda_2=0.1$.
The Chern--Simons couplings $\alpha,\beta$ in the full action
\cite{Ji2021,Landsteiner2016Notes} enter the anomalous Hall
responses but do not contribute to the background equations for the
ansatz below. The reduced action has no direct scalar or gauge
interaction terms between the two sets of matter fields. Both sets
source the Einstein equations and can influence each other through
their backreaction on the metric.

We take the static, homogeneous ansatz
\begin{equation*}
 \dd s^2=-u(r)\dd t^2+\frac{\dd r^2}{u(r)}
 +u(r)\dd x^2+f(r)\dd y^2+h(r)\dd z^2,
\end{equation*}
with $A=A_z(r)\dd z$, $\widehat A=C_y(r)\dd y$,
$\Phi_1=\phi_1(r)$ and $\Phi_2=\phi_2(r)$, where the
scalars are real and $r$ is the radial coordinate \cite{Ji2021}.
We refer to the $z$ and $y$ directions selected by the Weyl and
$Z_2$ axial sources, respectively, as the Weyl and $Z_2$ axes.
The $x$ direction is transverse to both.

To obtain the zero-temperature backgrounds, we start with the
asymptotic solutions in the IR and integrate the equations of
motion towards the UV boundary. By varying the free parameters
in the IR expansions, we obtain solutions with different values
of the boundary sources. In this procedure, the leading
coefficients of $u$, $f$ and $h$ near the boundary can differ
from one solution to another. As a result, the same coordinate
interval along a given direction need not correspond to the same
physical length in different backgrounds. Since we are interested
in comparing entanglement for regions of the same physical size
and orientation, we rescale the spatial coordinates so that the
boundary spatial metric is the same for all solutions. We define

\begin{equation*}
 S_x^2=\lim_{r\to\infty}\frac{u}{r^2},\qquad
 S_y^2=\lim_{r\to\infty}\frac{f}{r^2},\qquad
 S_z^2=\lim_{r\to\infty}\frac{h}{r^2},\qquad
 X_i=S_i x_i.
\end{equation*}

In terms of $X_i$, the boundary spatial metric is
$\sum_i \dd X_i^2$. For backgrounds with both axial sources
nonzero, the physical axial and scalar sources are

\begin{equation*}
 b=\frac{A_z(\infty)}{S_z}>0,\qquad
 c=\frac{C_y(\infty)}{S_y}>0,\qquad
 M_a=\lim_{r\to\infty}r\phi_a,\quad a=1,2.
\end{equation*}
The relative strengths of the scalar and axial sources are
parametrized by
\begin{equation}\label{eq:tuning-parameters}
 \mu_{\mathrm W}=\frac{M_1}{b},\qquad
 \mu_{Z_2}=\frac{M_2}{c},\qquad
 \rho=\frac{c}{b}.
\end{equation}
We call $\mu_{\mathrm W}$ and $\mu_{Z_2}$ the Weyl and $Z_2$
tuning parameters, respectively. They correspond to $\widehat M_1$
and $\widehat M_2$ in \cite{Ji2021}. Each dimensionless tuning
parameter controls the competition between its scalar and axial
sources.
The ratio $\rho$ sets the relative strength of the two axial sources,
and $M_2/b=\rho\mu_{Z_2}$.

In our numerical study of the Weyl--$Z_2$ model, we take the axial
sources to have equal strength, $b=c>0$ (i.e.\ $\rho=1$), and vary
$\mu_{\mathrm W}$ and $\mu_{Z_2}$ independently. Once the sources
are expressed in the rescaled boundary coordinates, we use $b$
as the energy unit. Our analytic results for the two-sector model
also apply to general positive $\rho$.

In these boundary coordinates, the IR metric can still have
different coefficients along the three spatial directions, even
when the IR geometry is locally AdS. The relative values of these
coefficients depend on the geometry between the UV and the IR and
determine the relative sizes of the regions as seen in the IR
geometry. We will study their effects on long-distance entanglement
in Section~\ref{Section3}.

\subsection{Anomalous Hall responses and the phase diagram}
\label{sec:phase-diagram}

The normalized anomalous Hall responses follow from the IR values
of the two axial fields through the Chern--Simons response formulas
\cite{Ji2021}:
\begin{equation}\label{eq:hall}
 \tilde{\sigma}_A
 \equiv\frac{\sigma_{\rm AHE}}{8\alpha b}
 =\frac{\lim\limits_{r\to 0} A_z(r)}{S_zb},\qquad
 \tilde{\sigma}_Z
 \equiv\frac{\sigma_{Z_2{\rm AHE}}}{8\beta c}
 =\frac{\lim\limits_{r\to 0} C_y(r)}{S_yc}.
\end{equation}
Here $\alpha$ and $\beta$ are the Chern--Simons couplings. The first is the normalized Weyl anomalous Hall conductivity, while the second describes the response of the additional conserved spin-like current dual to the auxiliary vector gauge field. The latter is motivated by the additional $Z_2$ anomaly in topological Dirac semimetals \cite{BurkovKim2016}. We use the vanishing or nonvanishing of the two Hall responses to distinguish the topological phases of the holographic model \cite{Ji2021,Chen2025Invariant}.

\begin{figure}[!htbp]
\centering
\includegraphics[width=0.75\textwidth]{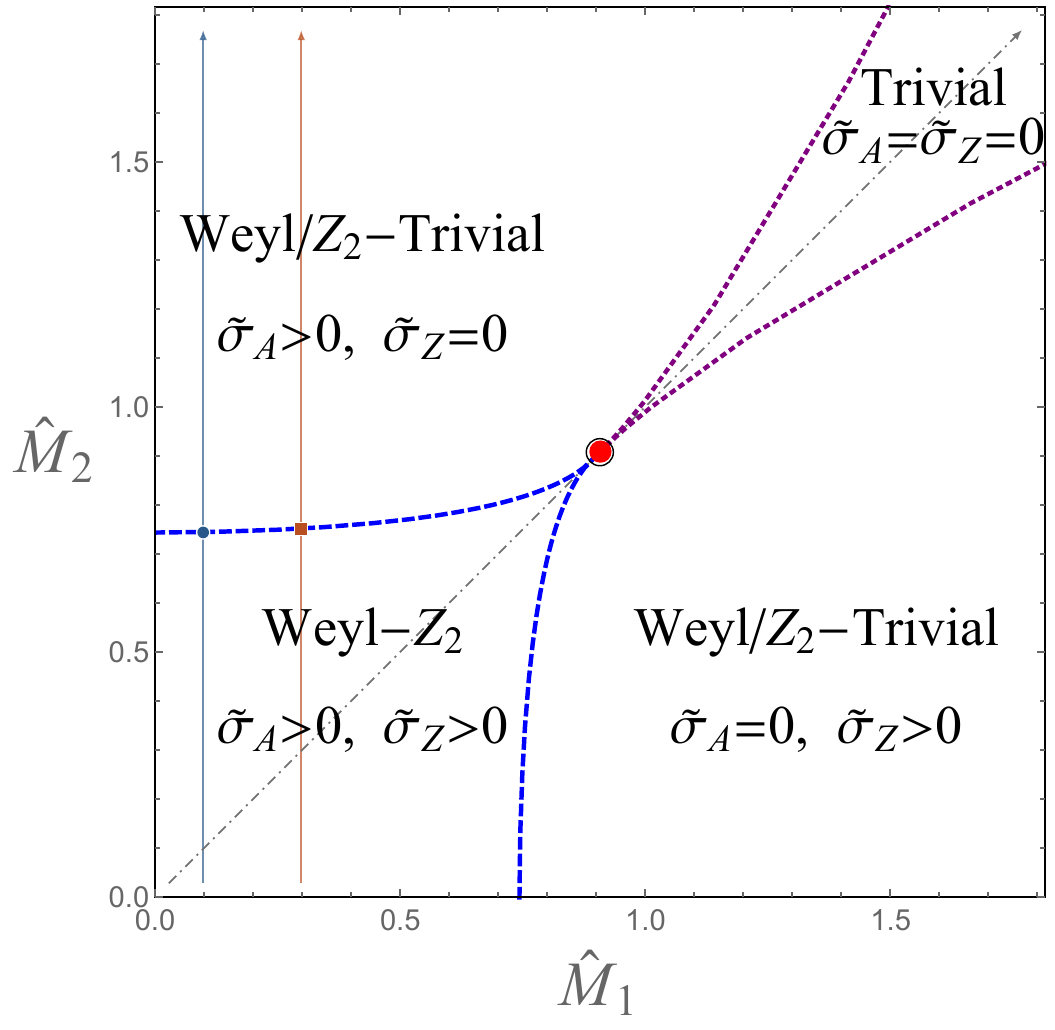}
\caption{
Selected paths in the zero-temperature Weyl--$Z_2$ phase diagram
at $\rho=1$, adapted from \cite{Ji2021}. The plotted coordinates
$\widehat M_1,\widehat M_2$ correspond to $\mu_{\mathrm W}$ and
$\mu_{Z_2}$, respectively. The vertical paths (I and II) have
$\mu_{\mathrm W}=0.1$ and $0.3$, and the diagonal has
$\mu_{\mathrm W}=\mu_{Z_2}$. Markers denote matched critical
backgrounds; the dashed and dotted curves are the original phase
boundaries. The couplings are $q_1=q_2=1$ and
$\lambda_1=\lambda_2=0.1$.
}
\label{fig:model-phase}
\end{figure}

At $\rho=1$, the phase diagram in Figure~\ref{fig:model-phase}
has four open noncritical regions separated by four critical
boundaries that meet at a Double-Critical point. Both Hall responses
are nonzero in the Weyl--$Z_2$ phase. At sufficiently small fixed
$\mu_{\mathrm W}$, increasing $\mu_{Z_2}$ across the critical
boundary takes the system into the Weyl--Trivial phase, where
$\tilde\sigma_Z=0$ and $\tilde\sigma_A$ remains nonzero.
In the exchange-related Trivial--$Z_2$ phase, only the $Z_2$
response is nonzero; both responses vanish in the Trivial--Trivial
phase. Through backreaction on the common geometry, each tuning
parameter can affect the critical value of the other. At the
Weyl--Critical boundary between Weyl--$Z_2$ and Weyl--Trivial,
the $Z_2$ Hall response vanishes, although the IR scaling geometry
differs from those of the adjacent noncritical phases. The scalar
source remains part of the bulk boundary value problem on both
sides of the transition.

\FloatBarrier

We mainly consider two paths at fixed $\mu_{\mathrm W}=0.1$
(Path~I) and $0.3$ (Path~II). As $\mu_{Z_2}$ increases, both
pass from Weyl--$Z_2$ through Weyl--Critical into Weyl--Trivial.
Using representative backgrounds on Path~I, we study how entanglement
changes with the sizes of the regions. By comparing the two paths,
we further investigate how the Weyl tuning parameter affects the
changes in entanglement along different directions as the $Z_2$
sector is tuned.
Along the symmetric diagonal, both sectors become critical
simultaneously. For each point on these paths, the parameters of the IR solution
are chosen to reproduce the specified UV sources.

In Section~\ref{sec:equalhall}, we also compare backgrounds with
the same anomalous Hall responses but different tuning parameters
within a noncritical phase, to see whether the entanglement along
different spatial directions can still differ.

\par\vspace{0.8em}
\noindent {\bf $\bullet$ Comparison with the holographic Weyl semimetal}
\label{sec:single-reference}
\par\nobreak\vspace{0.5em}

To understand the influence of the Weyl sector on entanglement
near the $Z_2$ transition, it is useful to compare our results
with those of a model in which only the $Z_2$ matter fields
are present. In particular, we would like to see whether the
presence of the Weyl sector changes the entanglement along
different spatial directions even when the IR scaling laws
are the same. For this purpose, we retain $(C_y,\phi_2)$ and set

\begin{equation*}
 A_z(r)\equiv0,\qquad \phi_1(r)\equiv0
\end{equation*}

throughout the bulk. The background equations then reduce to
those of the original holographic Weyl semimetal with one axial
gauge field and one scalar field \cite{Landsteiner2016}, with the
axial direction chosen to be $y$. We keep the same scalar mass
and couplings $q=q_2=1$ and $\lambda=\lambda_2=0.1$. The two
transverse directions $x$ and $z$ are related by rotational
symmetry. We use the same boundary coordinate normalization as
above. Since $b=0$ in this case, we use the remaining axial
source $c$ as the energy unit, and $\mu_{Z_2}=M_2/c$ is the
only tuning parameter ($\mu_{\mathrm W}$ and $\rho$ are undefined).

We denote the IR spatial scaling exponents by $\alpha_i$,
with $g_{ii}\propto r^{2\alpha_i}$ for $i=x,y,z$. In the
Weyl--$Z_2$, Weyl--Critical and Weyl--Trivial backgrounds studied
here, $\phi_1\to0$ and $A_z$ approaches a constant in the IR.
The Weyl matter fields do not contribute to the leading IR stress
tensor in these solutions, and the spatial scaling exponents
coincide with those of the corresponding solutions of the original
Weyl semimetal, as shown in Table~\ref{tab:single-pair-exponents}.
However, the Weyl matter fields can affect the geometry at finite
$r$, and hence the relative coefficients of the IR metric when
expressed in the physical boundary coordinates. This provides a
comparison of long-distance entanglement with and without the Weyl
sector at fixed IR scaling exponents. We discuss the Double-Critical
geometry separately in Section~\ref{Section3}, since the
scaling exponents along both axial directions are nontrivial.

\begin{table}[!htbp]
\centering\small
\begin{tabular}{lll}
\toprule
 Single-sector reference & Weyl--$Z_2$ model background
 & $(\alpha_x,\alpha_y,\alpha_z)$\\
\midrule
 Nontrivial & Weyl--$Z_2$ & $(1,1,1)$\\
 Critical & Weyl--Critical & $(1,\alpha_S,1)$\\
 Trivial & Weyl--Trivial & $(1,1,1)$\\
\bottomrule
\end{tabular}
\caption{Leading IR spatial exponents of the corresponding
single-sector and two-sector backgrounds at the couplings used
here. The axis of the single-sector reference is relabeled as $y$,
and $\alpha_S$ is its nontrivial exponent at criticality.}
\label{tab:single-pair-exponents}
\end{table}

\subsection{Entanglement quantities for strip regions}
\label{sec:entanglement-observables}

Having introduced the holographic backgrounds, we now describe how
we calculate the entanglement quantities for strip-shaped regions
in the boundary theory. Each strip has a finite width along one
spatial direction and extends infinitely along the other two.
By varying the widths of the strips and the distances between them,
we probe entanglement at different length scales. To study the dependence on the orientation of the strips, we
choose their width to lie along each of the three principal
spatial axes in turn.
In the following, we specify the strip configurations and the
holographic prescriptions for computing the entropic $c$-function,
the entanglement wedge cross section (EWCS), and the tripartite
genuine multi-entropy $\GMthree$.

The bulk backgrounds are translationally invariant, so it is
convenient to work with entanglement quantities per unit area of
the strip in the two infinite directions. For an entanglement
quantity $Q$, we define

\begin{equation}\label{eq:density}
 \widehat Q=\frac{4G_5 Q}{b^2 V_{\perp,\UV}},\qquad
 \bar L=b L_{{\rm strip},\UV},\qquad
 \bar l=b l_{\UV},\qquad
 \bar d=b d_{\UV}.
\end{equation}

Here $G_5$ is the five-dimensional Newton constant and
$V_{\perp,\UV}$ is the transverse area measured in the boundary
coordinates $X_i$. We use $\bar L$ for the width of a single
strip, $\bar l$ for the width of each adjacent strip in the
tripartite partition, and $\bar d$ for the separation of two
disjoint strips. All three lengths are dimensionless. Hats on
entanglement quantities denote the normalization in
Eq.~\eqref{eq:density}; hats on gauge fields follow the original
model notation. For the single-sector model described above, the same definitions
are used with $c$ in place of $b$ as the energy unit.

\par\vspace{0.8em}
\noindent {\bf $\bullet$ Holographic $c$-function for strip regions}
\par\nobreak\vspace{0.5em}

The Ryu--Takayanagi (RT) prescription gives the entanglement
entropy $S_A$ of a boundary region $A$ as the area of the minimal
bulk surface anchored on $\partial A$ and homologous to $A$,
divided by $4G_5$ \cite{RT2006,RyuTakayanagi2006Aspects,Nishioka2009}.

Let $\shat_{{\rm strip},i}^{\mathrm{ren}}(\bar L)$ be the
renormalized entanglement entropy density of a strip whose finite
width $\bar L$ is along the $i$ direction ($i=x,y,z$). We define
its holographic $c$-function as
\cite{MyersSingh2012,ChuGiataganas2020,Chen2026}

\begin{equation}\label{eq:strip-c-function}
 \widehat c_i(\bar L)
 =\frac{\bar L^3}{2}
 \frac{\partial\shat_{{\rm strip},i}^{\mathrm{ren}}}{\partial\bar L}
 =\frac{\bar L^3}{2}H(\bar r_{t,i}).
\end{equation}
The second equality follows from the Hamilton--Jacobi relation for
a smooth branch of connected RT surfaces with turning radius
$\bar r_{t,i}$. In dimensionless physical coordinates
$\bar X_i=bX_i$ and $\bar r=r/b$, the spatial volume factor is
$H=\sqrt{g_xg_yg_z}$, where $g_i$ are the spatial metric components.
For a strip normal to the principal axis $i$, the turning radius
satisfies
\begin{equation*}
 \bar L=2\int_{\bar r_t}^{\infty}
 \frac{P K_i}{H\sqrt{H^2-P^2}}\,\dd\bar r,
 \qquad P=H(\bar r_t),\qquad
 K_i=\sqrt{g_{\bar r\bar r}g_jg_k},
\end{equation*}
where $j,k$ are the transverse directions.

The factor $\bar L^3$ in Eq.~\eqref{eq:strip-c-function} reflects
the three spatial dimensions of the UV theory. We use the same definition for all three directions,
including at anisotropic critical points where the $c$-functions
need not approach finite constants at large $\bar L$ or be monotonic.
In a noncritical phase, we denote the finite IR limit of
$\widehat c_i$ by $c_i$. The factor $1/2$ is chosen so that $c_i$
is equal to the positive coefficient $C_{S,i}$ of the leading
width-dependent term in the strip entropy.

To renormalize the strip entropy, we subtract
$\bar R_c^2-s\log\bar R_c$ at a common UV cutoff, with
$\bar R=\bar r+\delta$ and
$s=(\mu_{\mathrm W}^2+\rho^2\mu_{Z_2}^2)/3$ from the
near-boundary expansion \cite{Ji2021}.
For the single-sector model with $A_z=\phi_1=0$
we use $s=\mu_{Z_2}^2/3$ and $c$ as the energy unit. The logarithmic
subtraction scale is one in the corresponding energy units.
At fixed sources, taking
the width derivative removes these local width-independent terms and
any finite straight-wall contribution.

\par\vspace{0.8em}
\noindent {\bf $\bullet$ Entanglement wedge cross section for separated strips}
\par\nobreak\vspace{0.5em}

The reduced state of two disjoint regions $A,B$ is generally mixed.
When the entanglement wedge of $A\cup B$ is connected, EWCS is the
minimal area of a bulk cross section that divides the wedge into
parts associated with $A$ and $B$, multiplied by $1/(4G_5)$.
Its proposed boundary dual is the entanglement of purification,
which minimizes a bipartition entropy over purifications of the
mixed state \cite{Terhal2002,Takayanagi2018,Nguyen2018}.
Reflected entropy uses a canonical purification and is twice EWCS
at leading semiclassical holographic order \cite{Dutta2021}.
These two-region quantities can also constrain multipartite
entanglement through their relations to ordinary entropies
\cite{Akers2020,Hayden2021}.

\begin{figure}[!htbp]
\centering
\FigureWithPanelLabels[width=\textwidth]{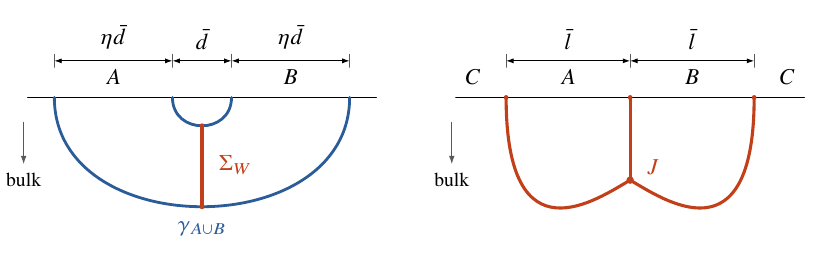}{%
  \FigurePanelLabel{.023}{.854}{a}%
  \FigurePanelLabel{.54}{.854}{b}%
}
\caption{
Holographic configurations for the EWCS and the
tripartite multi-entropy for strip regions, with the two
infinite directions suppressed. (a) Two strips of width
$\eta\bar d$ separated by $\bar d$; $\Sigma_W$ is the entanglement
wedge cross section in the connected wedge. (b) Two adjacent
strips of width $\bar l$ and their complement $C$. The connected
equal-tension Y-network gives $S^{(3)}$, from which $\GMthree$
is obtained by subtracting bipartite entropy contributions.
}
\label{fig:entanglement-geometry}
\end{figure}

We take $A$ and $B$ to be equal strips of width $\eta\bar d$
separated by $\bar d>0$ (Figure~\ref{fig:entanglement-geometry}(a)).
We vary the overall scale at fixed shape parameter $\eta$.
The RT configuration with the smaller area determines the wedge of
$A\cup B$ \cite{Headrick2010}. We compute EWCS for a connected
wedge and set it to zero when the wedge is disconnected.

\par\vspace{0.8em}
\noindent {\bf $\bullet$ Tripartite genuine multi-entropy for adjacent strips}
\par\nobreak\vspace{0.5em}

We partition the pure boundary state into two equal adjacent strips $A,B$ of width $\bar l$ and their complement $C$. The multi-entropy
$S^{(3)}(A:B:C)$ is symmetric in the three parties
\cite{Gadde2022,Gadde2023,Hu2026}. To subtract the contribution from
independent bipartite entanglement resources, we use the tripartite
genuine multi-entropy \cite{Iizuka2025,Iizuka2025More,YuanLiZhou2026},
\begin{equation*}
 \GMthree(A:B:C)=S^{(3)}(A:B:C)
 -\frac12\bigl[S_A+S_B+S_C\bigr].
\end{equation*}
This quantity is also denoted by $\kappa$
\cite{Iizuka2025,Chen2026Nodal,Ma2026Junction}. It vanishes for pure triangle
states constructed from independent bipartite entangled resources.
A nonzero value excludes this factorization but does not uniquely
determine the tripartite entanglement structure. The subtracted
entropies $S_A,S_B,S_C$ are those of the individual regions with
respect to their complements. For our partition, purity and
translation symmetry imply
\begin{equation*}
 S_A=S_B=S_{\rm strip}(\bar l),\qquad
 S_C=S_{AB}=S_{\rm strip}(2\bar l),
\end{equation*}
so that
\begin{equation*}
 \GMthree=S^{(3)}-S_{\rm strip}(\bar l)
 -\tfrac12 S_{\rm strip}(2\bar l).
\end{equation*}
We evaluate $S^{(3)}$ using the proposed holographic
prescription \cite{Gadde2022,GaddeHarperKrishna2025,Iizuka2025,Chen2026Nodal}.
For the adjacent-strip configuration considered here,
we use the Y-shaped network shown in
Figure~\ref{fig:entanglement-geometry}(b), which divides
the static bulk slice into three regions associated with
$A$, $B$ and $C$. The three surfaces meet at a common
junction with mutual angles of $120^\circ$, as required
by the extremization of the total area. The multi-entropy
is obtained from the area of the network with the same
$1/(4G_5)$ normalization as the RT surfaces.

\FloatBarrier

In the analytic calculations, we retain the respective length
scales $\bar L$, $\bar d$ and $\bar l$.
For the numerical comparison in Section~\ref{sec:width-scan},
we take each individual strip to have the same width $\bar L$
in all three constructions, setting $\eta=2$ and
$\bar d=\bar L/2$ for EWCS, and $\bar l=\bar L$ for genuine
multi-entropy.

%% file: Sections/Section3.tex
\section{Long-distance entanglement and the IR geometry}
\label{Section3}

As the sizes of the boundary regions increase, the bulk surfaces in the calculation of entanglement extend deeper into the IR. In an anisotropic system, however, strips of the same physical width can reach different radial depths depending on their orientations. We study how the IR geometry determines the long-distance behavior of the three entanglement quantities introduced in Section~\ref{sec:entanglement-observables}, and which properties of this behavior retain the influence of physics at shorter distances.

In the dimensionless coordinates $\bar r=r/b$ and $\bar X_i=bX_i$ introduced in Section~\ref{Section2}, the spatial part of the metric in the IR takes the form
\begin{equation}\label{eq:IRmetric}
 \dd s^2
 \simeq\frac{\dd\bar r^2}{a_r\bar r^2}
 +\sum_{i=x,y,z}a_i\bar r^{2\alpha_i}\dd\bar X_i^2,
 \qquad
 a_r=u_{\IR},\quad
 a_i=\frac{a_i^{\rm raw}b^{2\alpha_i-2}}{S_i^2}.
\end{equation}
Here $u(r)\simeq u_{\IR}r^2$ and $g_{ii}(r)\simeq a_i^{\rm raw}r^{2\alpha_i}$ are the leading IR behaviors of the metric functions, and $S_i$ are the coordinate rescalings used to fix the UV boundary metric. The exponents $\alpha_i$ describe how the spatial lengths scale with $\bar r$, while $a_r$ sets the radial length scale. Together they specify the local IR spatial geometry in our radial convention. The coefficients $a_i$ can be absorbed into spatial coordinate rescalings in the IR metric, but these rescalings also change the sizes and shapes of the strips. With the UV coordinates fixed, $a_i$ are determined by the complete bulk solution with sources $(\rho,\mu_{\mathrm W},\mu_{Z_2})$, and can therefore retain information about the geometry outside the IR scaling region.

In the following we assume positive $\alpha_i$ and metric coefficients, as in the IR solutions of the Weyl--$Z_2$ semimetal, and use the normalization in eq.~\eqref{eq:density}. The derivation applies to general $\rho>0$, while the numerical calculations in this work are performed at $\rho=1$.

\subsection{Scaling of entanglement at large distances}
\label{sec:kernels}

We first derive the large-width behavior of the strip $c$-function, EWCS and genuine multi-entropy. The relation between the strip width and the radial depth reached by the bulk surfaces will be important for understanding both the scaling laws and the leading coefficients.

\par\vspace{0.8em}
\noindent {\bf $\bullet$ Holographic $c$-function for a strip}
\par\nobreak\vspace{0.5em}

Consider a strip of finite width along $i$ and infinite extent along $j$ and $k$, where $\{i,j,k\}=\{x,y,z\}$. It is useful to introduce
\begin{equation*}
 \alpha_V=\alpha_x+\alpha_y+\alpha_z,\qquad
 \nu_i=\frac{\alpha_V-\alpha_i}{\alpha_i}.
\end{equation*}
The sum $\alpha_V$ describes the scaling of the spatial volume in the bulk. The exponent $\nu_i$ is the sum of the two transverse scaling exponents divided by the exponent along the strip width. It will determine the power with which the width-dependent part of the strip entropy decays.

In the IR metric, the area density of one half of the RT surface is
\begin{equation*}
 \mathcal L_i=\sqrt{K_i^2+H^2\bar X_i'^2},\qquad
 H=\sqrt{a_xa_ya_z}\bar r^{\alpha_V},\qquad
 K_i=\sqrt{\frac{a_ja_k}{a_r}}\bar r^{\alpha_V-\alpha_i-1},
\end{equation*}
where the prime denotes a derivative with respect to $\bar r$. The factor $H$ is the volume density of the three spatial directions at fixed radius, and $K_i$ is the area density of a straight radial surface extending along $j$ and $k$. Since the area does not depend explicitly on $\bar X_i$, there is a conserved momentum. At the turning point $\bar r_t$ of the RT surface its value is $H_t=H(\bar r_t)$, and the surface profile obeys
\begin{equation*}
 \frac{H^2\bar X_i'}{\sqrt{K_i^2+H^2\bar X_i'^2}}=H_t,
 \qquad
 \bar X_i'=\frac{H_t K_i}{H\sqrt{H^2-H_t^2}}.
\end{equation*}
Integrating over the two halves of the surface, we obtain the leading relation between the full strip width and its turning radius,
\begin{equation*}
 \bar L\sim D_{{\rm RT},i}\bar r_t^{-\alpha_i},\qquad
 D_{{\rm RT},i}=\frac{B(s_i,1/2)}{\alpha_V\sqrt{a_ra_i}},
 \qquad s_i=\frac{\alpha_V+\alpha_i}{2\alpha_V},
\end{equation*}
where $B$ is the beta function. Thus the exponent $\alpha_i$ determines how rapidly the surface moves into the IR as the strip becomes wider, while $a_i$ affects the width required to reach a given radial depth. This relation also gives the leading term in the complete bulk geometry: as $\bar r_t\to0$, the contribution to the width from outside the IR scaling region is subleading \cite{Chen:2026rew}. The estimates are given in Appendix~\ref{AppendixA1}.

The derivative of the strip entropy with respect to its width is $H_t$. Using the width relation above in the definition of the $c$-function in eq.~\eqref{eq:strip-c-function}, we find
\begin{equation}\label{eq:c-function-ir}
 \begin{aligned}
 \widehat c_i(\bar L)&\sim C_{c,i}\bar L^{2-\nu_i},\\
 C_{c,i}&=\frac{\sqrt{a_xa_ya_z}}{2}D_{{\rm RT},i}^{\nu_i+1}
 =\frac{\nu_i}{2}C_{S,i}.
 \end{aligned}
\end{equation}
Integrating the entropy derivative with respect to $\bar L$ gives
\begin{equation}\label{eq:strip-entropy-ir}
 \begin{aligned}
 \shat_{{\rm strip},i}^{\mathrm{ren}}(\bar L)
 &=S_{0,i}-C_{S,i}\bar L^{-\nu_i}+o(\bar L^{-\nu_i}),\\
 C_{S,i}&=\frac{\sqrt{a_xa_ya_z}}{\nu_i}D_{{\rm RT},i}^{\nu_i+1}>0.
 \end{aligned}
\end{equation}
The constant $S_{0,i}$ receives contributions from the full bulk geometry and depends on the UV subtraction scheme. The width derivative removes it. The decay power $\nu_i$ reflects how the transverse area at the turning radius scales with the strip width: $\bar r_t^{\alpha_j+\alpha_k}\sim\bar L^{-\nu_i}$. While this power is fixed by the IR exponents, the coefficients $C_{S,i}$ and $C_{c,i}$ also depend on the relative spatial scales $a_i$ acquired along the flow. In the noncritical phases, $\nu_i=2$ and the $c$-function approaches a constant $c_i=C_{c,i}=C_{S,i}$, which need not be the same for strips of different orientations.

\par\vspace{0.8em}
\noindent {\bf $\bullet$ Entanglement wedge cross section}
\par\nobreak\vspace{0.5em}

The EWCS probes correlations between two separated strips. We keep the ratio $\eta$ of the strip width to their separation fixed, so that increasing $\bar d$ takes both strips and their separation to large length scales. The first question is whether their entanglement wedge remains connected. We compare the area corresponding to $\shat_{{\rm strip},i}(\bar d)+\shat_{{\rm strip},i}((2\eta+1)\bar d)$ with that corresponding to $2\shat_{{\rm strip},i}(\eta\bar d)$. Using eq.~\eqref{eq:strip-entropy-ir}, both the width-independent term and the positive coefficient $C_{S,i}$ cancel from the inequality. Away from degeneracy, the wedge is connected in the large-width limit if
\begin{equation*}
 \mathcal F_i(\eta)=1+(2\eta+1)^{-\nu_i}-2\eta^{-\nu_i}>0.
\end{equation*}
Thus at fixed $\eta$ the leading connectivity criterion depends only on the IR scaling exponent $\nu_i$, even if the strip entropy coefficients differ considerably between backgrounds.

For a connected wedge, the cross section is a straight radial surface between the turning points of the RT surfaces for widths $\bar d$ and $(2\eta+1)\bar d$. Its area is the integral of $K_i$ between these two radii. Expressing the radii in terms of the widths gives
\begin{equation}\label{eq:coefficients}
 \CE{i}(\eta)=\frac{\sqrt{a_ja_k/a_r}}{\alpha_V-\alpha_i}
 D_{{\rm RT},i}^{\nu_i}[1-(2\eta+1)^{-\nu_i}],
\end{equation}
with
\begin{equation*}
 \ehat{i}(\eta,\bar d)\sim\CE{i}(\eta)\bar d^{-\nu_i}
 \quad(\mathcal F_i>0).
\end{equation*}
The EWCS thus decays with the same power as the width-dependent part of the strip entropy. Its coefficient depends on the area of the straight radial surface and the width--turning-radius relation. The EWCS is zero for $\mathcal F_i<0$. At exact degeneracy we use the disconnected value in the pure scaling metric; in a complete bulk solution the subleading entropy terms determine the connectivity. We choose $\eta=2$, for which the principal IR configurations studied below are connected. At finite widths, we use the full strip entropies to determine the connectivity.

\par\vspace{0.8em}
\noindent {\bf $\bullet$ Genuine multi-entropy}
\par\nobreak\vspace{0.5em}

Unlike the strip entropy and EWCS, $\GMthree$ involves subtracting bipartite entropy contributions. Can this subtraction remove the leading term at large distances? We consider the two adjacent strips and their complement in Figure~\ref{fig:entanglement-geometry}(b), using the connected equal-tension Y-network described in Section~\ref{sec:entanglement-observables}.

The two side surfaces of the network obey the same first integral as the RT surface. Force balance at the $120^\circ$ junction gives the relation between the turning radius $\bar r_t$ of a side surface and the junction radius $\bar r_J$,
\begin{equation*}
 \frac{H(\bar r_t)}{H(\bar r_J)}=\frac{\sqrt3}{2},\qquad
 \bar r_J=(3/4)^{-1/(2\alpha_V)}\bar r_t.
\end{equation*}
The same local junction condition is used in confining holographic constructions \cite{IizukaMiyata2026}. Each side surface passes through its turning point before reaching the junction. Integrating its profile, we find the width of each adjacent strip,
\begin{equation*}
 \bar l\sim D_{Y,i}\bar r_t^{-\alpha_i},\qquad
 D_{Y,i}=\frac{2B(s_i,1/2)-B_{3/4}(s_i,1/2)}
 {2\alpha_V\sqrt{a_ra_i}},
\end{equation*}
where $B_z$ is the unregularized incomplete Beta function. The power of $\bar r_t$ is the same as in the RT width relation, but the numerical factor is different because the network extends over a different radial interval for the same strip width. The width-dependent part of the network area is
\begin{equation*}
 \shat_i^{(3),\IR,\mathrm{wd}}(\bar l)
 =-\frac{2\sqrt{a_xa_ya_z}}{\nu_i}
 D_{Y,i}^{\nu_i+1}\bar l^{-\nu_i}.
\end{equation*}
At a common cutoff, the three straight-surface contributions cancel against those of the weighted RT entropies in the definition of $\GMthree$. In the scaling metric these include the common term $3\sqrt{a_ja_k/a_r}\,\Lambda^{\alpha_V-\alpha_i}/(\alpha_V-\alpha_i)$. Using eq.~\eqref{eq:strip-entropy-ir} for the bipartite entropies, we obtain
\begin{equation}\label{eq:GM-coefficient}
 \begin{aligned}
 \CGM{i}&=\frac{\sqrt{a_xa_ya_z}}{\nu_i}
 \left[(1+2^{-\nu_i-1})D_{{\rm RT},i}^{\nu_i+1}
       -2D_{Y,i}^{\nu_i+1}\right],\\
 \GMhat_i(\bar l)&\sim\CGM{i}\bar l^{-\nu_i}.
 \end{aligned}
\end{equation}
The difference in square brackets arises from the distinct radial profiles of the RT surface and the Y-network, and is strictly positive for $\nu_i>0$, as shown in Appendix~\ref{AppendixA2}. The subtraction cancels the width-independent terms and leaves a nonzero genuine multi-entropy that decays with the same power as the EWCS.

\par\vspace{0.8em}
\noindent {\bf $\bullet$ Relations among the leading coefficients}
\par\nobreak\vspace{0.5em}

The same IR exponents govern the large-width behavior of the three quantities. We now ask how their leading coefficients change when the exponents remain fixed but the relative spatial scales in the IR vary.

To write the results in a common form, we use
\begin{equation*}
 w_i=\frac{\alpha_i}{\alpha_V},\qquad p_i=\nu_i+1=\frac{1}{w_i},
 \qquad s_i=\frac{1+w_i}{2}.
\end{equation*}
Here $w_i$ is the fraction of the spatial volume scaling exponent associated with direction $i$. Let $\kappa_V=\alpha_V\sqrt{a_r}$ and $A=\operatorname{diag}(a_x,a_y,a_z)$, so that $\sqrt{\det A}$ is the constant factor in $H$. The geometric meaning of $\kappa_V$ will be explained in Section~\ref{sec:critical-scaling}. For the two width relations, write $B_i=B(s_i,1/2)$ and $Y_i=B_i-\tfrac12 B_{3/4}(s_i,1/2)$, so that $D_{{\rm RT},i}=B_i/(\kappa_V\sqrt{a_i})$ and $D_{Y,i}=Y_i/(\kappa_V\sqrt{a_i})$. The leading coefficients $Q_i\in\{C_{c,i},\CE{i},\CGM{i}\}$ can then all be written as
\begin{equation}\label{eq:common-ir-factor}
 Q_i=\mathcal K_{Q,i}\sqrt{\det A}
       \left(\kappa_V\sqrt{a_i}\right)^{-p_i},
\end{equation}
where the dimensionless factors $\mathcal K_{Q,i}$ are
\begin{equation}\label{eq:common-ir-kernels}
 \begin{aligned}
 \mathcal K_{c,i}&=\tfrac12 B_i^{p_i},\\
 \mathcal K_{E,i}(\eta)&=\frac{B_i^{p_i-1}}{1-w_i}
                   [1-(2\eta+1)^{-(p_i-1)}],\\
 \mathcal K_{\mathrm{GM},i}&=
 \frac{(1+2^{-p_i})B_i^{p_i}-2Y_i^{p_i}}{p_i-1}.
 \end{aligned}
\end{equation}
The EWCS expression is for a connected wedge. Although the factors $\mathcal K_{Q,i}$ differ between the three quantities, they depend only on the IR scaling exponents and the choice of partition. All three coefficients contain exactly the same dependence on the metric coefficients in eq.~\eqref{eq:common-ir-factor}. In particular, varying the UV sources without changing the local IR scaling geometry changes the three coefficients along a given axis by the same fractional amount. The nonzero result for genuine multi-entropy shows that this dependence survives the bipartite entropy subtraction.

More explicitly, the ratios of the EWCS and genuine multi-entropy coefficients to the $c$-function coefficient are
\begin{equation}\label{eq:partitionratios}
 \frac{\CE{i}}{C_{c,i}}=
 \frac{2[1-(2\eta+1)^{-\nu_i}]}{(1-w_i)B_i},\qquad
 \frac{\CGM{i}}{C_{c,i}}=
 \frac{2}{\nu_i}\left[1+2^{-p_i}-2(Y_i/B_i)^{p_i}\right].
\end{equation}
Neither ratio depends on $a_i$ or $a_r$, and the second is positive for $\nu_i>0$, as proven in Appendix~\ref{AppendixA2}. Thus, given the IR exponents and partition shapes, any one of the three coefficients along a given axis determines the other two.

To understand how these relations are reached as the strips become larger, we can also compare the three quantities at finite width. As described in Section~\ref{sec:entanglement-observables}, we choose the width of each strip to be the same, $\bar l=\bar L=\eta\bar d$. Multiplying by the appropriate powers of the lengths gives the ratios
\begin{equation}\label{eq:finite-partitions}
 \begin{aligned}
 R_{E,i}(\bar L)&=\frac{\bar d^2\ehat{i}(\eta,\bar d)}
                       {\widehat c_i(\bar L)}
   \ \longrightarrow\ \eta^{\nu_i-2}\frac{\CE{i}}{C_{c,i}},\\
 R_{\mathrm{GM},i}(\bar L)&=\frac{\bar L^2\GMhat_i(\bar L)}
                       {\widehat c_i(\bar L)}
   \ \longrightarrow\ \frac{\CGM{i}}{C_{c,i}} .
 \end{aligned}
\end{equation}
The limits are taken at fixed sources and $\eta$ as $\bar L\to\infty$. The factor $\eta^{\nu_i-2}$ comes from the use of the separation $\bar d$ as the length scale of EWCS. At finite widths, the three geometric constructions probe different radial intervals, so the ratios can depend on the background and strip orientation.

\subsection{Universal relations in locally AdS IR geometries}
\label{sec:universal-directional}

In all four noncritical phases of the holographic Weyl--$Z_2$ semimetal, the IR geometry is locally AdS, with $\alpha_x=\alpha_y=\alpha_z=1$. The decay power is then $\nu_i=2$ in every direction, but even backgrounds with identical local IR geometries can have very different coefficients. A central question is whether we can recover the universal IR information from these coefficients without knowing the relative spatial scales acquired along the flow from the UV to the IR.

To see how this works, consider the geometry of the strip. The change of coordinates $\widetilde X_i=\sqrt{a_i}\,\bar X_i$ makes the local IR spatial metric isotropic. A strip of width $\bar L$ along $i$ and transverse area $\bar V_\perp=b^2 V_{\perp,\UV}$ in the boundary coordinates then has width $\sqrt{a_i}\bar L$ and transverse area $\sqrt{a_ja_k}\bar V_\perp$ in the isotropic IR coordinates. The width-dependent entanglement in AdS is proportional to the transverse area divided by the square of the width. As a result, expressing it per unit transverse area in the UV coordinates introduces a factor $\sqrt{a_ja_k}/a_i$. The same factor is obtained for the $c$-function from the width derivative, and for EWCS and genuine multi-entropy at fixed partition shape. Equation~\eqref{eq:common-ir-factor} therefore reduces to
\begin{equation}\label{eq:common-noncritical-factor}
 Q_i=k_Q L_{\IR}^{3}\frac{\sqrt{a_ja_k}}{a_i},\qquad
 L_{\IR}=a_r^{-1/2},
\end{equation}
where $L_{\IR}$ is the IR AdS radius and $k_Q=\mathcal K_{Q,i}|_{w_i=1/3}/27$ is a constant specific to each entanglement quantity and partition shape, independent of the strip orientation.

For instance, at fixed $L_{\IR}$, if $a_i$ increases while $a_j$ and $a_k$ remain fixed, a strip along $i$ has a larger width in the isotropic IR coordinates, which suppresses its entanglement coefficient. For strips along the other two axes, the transverse area in the IR increases, enhancing their coefficients. In the product of the three coefficients, every spatial metric coefficient appears once in the denominator and twice under the square root in the numerator. All these factors cancel, giving
\begin{equation}\label{eq:entanglement-geometric-mean}
 \mathcal Q\equiv(Q_xQ_yQ_z)^{1/3}=k_Q L_{\IR}^3.
\end{equation}
The geometric mean depends only on the IR AdS radius at fixed partition shape and normalization. In an isotropic flow, $a_x=a_y=a_z$ and each coefficient is proportional to $L_{\IR}^3$, as is the IR central charge in five-dimensional Einstein gravity \cite{MyersSingh2012}. Equation~\eqref{eq:entanglement-geometric-mean} recovers this information even in anisotropic flows, and holds separately for the $c$-function, EWCS and genuine multi-entropy.

It is useful to separate this overall scale from the variation of entanglement with strip orientation. We divide each coefficient by its geometric mean and define
\begin{equation}\label{eq:normalized-directional-strength}
 q_i\equiv\frac{Q_i}{\mathcal Q}
 =\frac{\sqrt{\det A}}{a_i^{3/2}},\qquad q_xq_yq_z=1.
\end{equation}
The $q_i$ measure the strengths of entanglement relative to the geometric mean. Their ratios $q_i/q_j=(a_j/a_i)^{3/2}$ reflect the relative spatial scales between the UV and IR. Only two of the three $q_i$ are independent. At fixed IR radius, an increase of one coefficient must be accompanied by a decrease of at least one other coefficient, since their product is fixed. This is a relation among the leading coefficients, rather than a conservation law for the entanglement of the state.

For comparison between different entanglement quantities, the constants in eq.~\eqref{eq:common-noncritical-factor} for the $c$-function and EWCS are explicitly
\begin{equation*}
 k_c=\frac{B(2/3,1/2)^3}{54},\qquad
 k_E(\eta)=\frac{B(2/3,1/2)^2}{18}[1-(2\eta+1)^{-2}].
\end{equation*}
Using also the genuine multi-entropy coefficient, for $\eta=2$ we have
\begin{equation}\label{eq:coefficient-ratio}
 c_i=C_{S,i}\simeq0.8983\,\CE{i},\qquad
 \CGM{i}\simeq0.3963\,\CE{i}.
\end{equation}
Here $c_i$ is the large-width plateau of the $c$-function. The comparison of EWCS and genuine multi-entropy themselves also requires the factor $(\bar d/\bar l)^2$ because of their different length variables.

The asymptotic UV geometry provides a simple reference for the geometric mean. In the unit-radius UV AdS metric all the metric coefficients and exponents in eq.~\eqref{eq:IRmetric} are equal to one, so that
\begin{equation}\label{eq:common-uv-limit}
 \lim_{\bar L\to0}\widehat c_i(\bar L)=k_c
 =\frac{B(2/3,1/2)^3}{54}.
\end{equation}
At fixed partition shapes, the corresponding leading small-width EWCS and genuine multi-entropy coefficients are $k_E$ and $k_{\mathrm{GM}}$. For each quantity the ratio of the noncritical IR geometric mean to the UV coefficient is therefore $L_{\IR}^3$. In this model the scalar values at the IR vacua determine the AdS radii, which are constant within the respective noncritical phases. Different phases with the same IR AdS radius must have the same geometric mean, even if their anomalous Hall responses differ. In Section~\ref{Section4} we examine this prediction and study the changes in the individual coefficients as the two sectors are tuned.

The cancellation is a consequence of strip geometry and AdS scaling, independent of the matter content. In $d$ spatial dimensions, strip area densities scaling as the inverse $(d-1)$-th power of the width give $Q_i\propto L_{\IR}^d\sqrt{\det A}/a_i^{d/2}$. The geometric mean over the $d$ principal axes is proportional to $L_{\IR}^d$, independent of the UV sources at fixed local IR geometry and partition.

\par\vspace{0.8em}
\noindent {\bf $\bullet$ Entanglement for rotated strips}
\label{sec:rotation}
\par\nobreak\vspace{0.5em}

So far we have considered strips whose widths are along the principal axes. Do the coefficients along these axes also determine the entanglement at intermediate angles? We first consider rotations in the $y$--$z$ plane, since the two axial sources of the Weyl--$Z_2$ model lie along these axes. Let $\theta$ be the angle between the strip normal and the $z$ axis, with rotated coordinates
\begin{equation*}
 \bar X_\perp=\bar X_y\sin\theta+\bar X_z\cos\theta,\qquad
 \bar X_\parallel=\bar X_y\cos\theta-\bar X_z\sin\theta,
 \qquad 0\leq\theta\leq\pi/2.
\end{equation*}
The width is along $\bar X_\perp$: $\theta=0$ gives the $z$ normal and $\theta=\pi/2$ the $y$ normal. Rotating the strip changes its proper width and transverse area in the anisotropic geometry. The spatial volume factor $H$ is unchanged, while the area density of a straight radial surface becomes
\begin{equation}\label{eq:angular-wall}
 K_\theta=\frac{\sqrt{a_xa_ya_z}}{\sqrt{a_r}}\bar r^{\alpha_V-1}
 \sqrt{\frac{\sin^2\theta}{a_y\bar r^{2\alpha_y}}
       +\frac{\cos^2\theta}{a_z\bar r^{2\alpha_z}}}.
\end{equation}
The two terms under the square root come from the $y$ and $z$ components of the strip normal. The area functional retains its form with $K_i$ replaced by $K_\theta$, so the first integral and Y-network junction condition still apply. The off-diagonal metric component must be retained in deriving this result; the details are given in Appendix~\ref{AppendixA3}. See also \cite{LiuNiuWu2019}.

When $\alpha_y=\alpha_z$, the two terms in eq.~\eqref{eq:angular-wall} have the same radial dependence. The rotation therefore changes the coefficient of the radial area but not its scaling. With $\nu=\alpha_V/\alpha_y-1$, the width relation gives
\begin{equation}\label{eq:angular}
 \begin{aligned}
 \widehat c(\theta;\bar L)&\sim C_{c,z}F_\theta\bar L^{2-\nu},\\
 \widehat E_W(\theta;\eta,\bar d)&\sim\CE{z}(\eta)F_\theta\bar d^{-\nu},\\
 \GMhat(\theta;\bar l)&\sim\CGM{z}F_\theta\bar l^{-\nu},\\[-2pt]
 F_\theta&=\left(\cos^2\theta+\frac{a_z}{a_y}\sin^2\theta\right)^{(\nu+1)/2}.
 \end{aligned}
\end{equation}
The factor $F_\theta$ is simply the leading coefficient at angle $\theta$ divided by that at $\theta=0$; it is the same for the three quantities at fixed partition shapes (for a connected wedge in the case of EWCS). Thus the long-distance coefficients along $y$ and $z$ already determine the entire angular dependence in this plane. If $a_z>a_y$, entanglement becomes stronger as the strip normal is rotated from $z$ towards $y$; if $a_z<a_y$, it becomes weaker. When $a_y=a_z$, the leading coefficients are independent of the angle. In particular, for locally AdS geometries this variation with angle comes entirely from the relative spatial scales established between the UV and the IR, even though the local IR geometry is isotropic.

For a general strip orientation in a locally AdS IR geometry, the same result can be expressed compactly using the unit vector $\boldsymbol n$ along the strip width in the physical boundary coordinates. The effective normal metric component for a spatial metric $g$ is $(\boldsymbol n^Tg^{-1}\boldsymbol n)^{-1}$, after accounting for the two transverse directions. Equation~\eqref{eq:common-noncritical-factor} then gives the leading coefficient as
\begin{equation}\label{eq:entanglement-angular-tensor}
 \begin{aligned}
 Q(\boldsymbol n)&=\mathcal Q
     (\boldsymbol n^T\mathsf T\boldsymbol n)^{3/2},\\
 \mathsf T&=(\det A)^{1/3} A^{-1},\qquad \det\mathsf T=1.
 \end{aligned}
\end{equation}
The matrix $\mathsf T$ describes the angular dependence separately from the overall scale $\mathcal Q$. Its eigenvalues $q_i^{2/3}$ are the same for all three quantities. The geometric mean in eq.~\eqref{eq:entanglement-geometric-mean} requires the principal axes of the metric, since the product over three arbitrary orthogonal normals generally retains angular information. If the principal axes are not known, one may instead fit the quadratic form $Q(\boldsymbol n)^{2/3}=\boldsymbol n^T\mathsf M_Q\boldsymbol n$ to the angular data and obtain $\mathcal Q=\sqrt{\det\mathsf M_Q}$.

\subsection{Entanglement at anisotropic critical points}
\label{sec:critical-scaling}

The locally AdS IR geometries discussed in the previous subsection describe the four noncritical phases of the holographic Weyl--$Z_2$ semimetal. At the topological critical points, however, the spatial scaling exponents in the IR can differ between axes. The long-distance entanglement can therefore exhibit different scaling powers as well as different leading coefficients along these axes. We investigate whether the geometric mean relation can be generalized to this case, and how unequal scaling exponents affect the entanglement of strips with different orientations.

\par\vspace{0.8em}
\noindent {\bf $\bullet$ Scaling along the principal axes}
\par\nobreak\vspace{0.5em}

At a Weyl--Critical point, the $Z_2$ sector is critical and the Weyl sector remains nontrivial. The spatial scaling exponents in the IR are $(\alpha_x,\alpha_y,\alpha_z)=(1,\alpha_S,1)$ with $0<\alpha_S<1$. Equation~\eqref{eq:c-function-ir} and the definition of $\nu_i$ give
\begin{equation}\label{eq:WCexponents}
 \nu_x=\nu_z=1+\alpha_S,\qquad \nu_y=\frac{2}{\alpha_S}.
\end{equation}
The width-dependent term in the strip entropy (in magnitude), the EWCS and genuine multi-entropy all decay more slowly along $x$ and $z$ than in locally AdS geometries, and more rapidly along the critical $y$ axis. Correspondingly, the $c$-function grows with width along $x$ and $z$ and decays along $y$. At the symmetric Double-Critical point, the exponents are $(1,\alpha_D,\alpha_D)$, and
\begin{equation}\label{eq:DCpowers}
 \nu_x=2\alpha_D,\qquad \nu_y=\nu_z=1+\frac{1}{\alpha_D}.
\end{equation}
For $0<\alpha_D<1$, the decay along the $x$ axis is slower than in AdS, while it is faster along both $y$ and $z$. The growth of the $c$-function along $x$ and its decay along $y$ and $z$ reflect this difference in scaling. These powers are fixed by the critical IR geometry, independently of the relative spatial scales in the UV coordinates.

\par\vspace{0.8em}
\noindent {\bf $\bullet$ A universal weighted geometric mean}
\par\nobreak\vspace{0.5em}

When the IR spatial scaling exponents are different, the entanglement coefficients along different directions depend on the spatial scales $a_i$ through different powers, as shown in eq.~\eqref{eq:common-ir-factor}. The ordinary geometric mean considered in the previous subsection therefore no longer eliminates the dependence on $a_i$. Can we find a different combination of the entanglement coefficients that is still determined solely by the local IR geometry?

To construct such a combination, we first divide each coefficient $Q_i$ by $\mathcal K_{Q,i}$ to remove the dependence specific to the choice of entanglement quantity and partition shape. We then introduce a weighted geometric mean $\mathcal G_Q$ of the three normalized coefficients, with weights $w_i=\alpha_i/\alpha_V$ determined by the relative spatial scaling exponents. With this choice, $\sum_i w_i=1$ and $w_ip_i=1$, so that the dependence on the spatial scales $a_i$ cancels exactly:
\begin{equation}\label{eq:weighted-geometric-mean}
 \begin{aligned}
 \mathcal G_Q&\equiv\prod_{i=x,y,z}
       \left(\frac{Q_i}{\mathcal K_{Q,i}}\right)^{w_i}\\
 &=\sqrt{\det A}\prod_i(\kappa_V\sqrt{a_i})^{-1}
   =\kappa_V^{-3}.
 \end{aligned}
\end{equation}
Remarkably, the weighted geometric mean takes the same value for all three entanglement quantities and depends only on the local IR geometry through $\kappa_V$. Thus, even at anisotropic critical points, where both the scaling powers and the leading coefficients differ between spatial directions, long-distance entanglement along these directions still satisfies a universal relation. The anisotropic scaling of the IR geometry determines how the entanglement coefficients along different spatial directions must be combined to eliminate the influence of the geometry connecting the UV and the IR.

What does this result tell us about the critical IR geometry? Let $\varrho$ be the proper radial distance increasing towards the UV, with $\dd\varrho=\dd\bar r/(\sqrt{a_r}\bar r)$ in the scaling region. The proper length of a unit coordinate interval along $i$ at fixed radius is $\sqrt{a_i}\bar r^{\alpha_i}$, so its logarithmic rate of change with proper radial distance is $\alpha_i\sqrt{a_r}$. Adding these rates along the three axes gives the rate of change of the spatial volume density $H=\sqrt{\det A}\bar r^{\alpha_V}$,
\begin{equation*}
 \frac{\dd\ln H}{\dd\varrho}=\alpha_V\sqrt{a_r}=\kappa_V.
\end{equation*}
Hence the weighted combination has a simple geometric meaning,
\begin{equation}\label{eq:volume-growth-invariant}
 \mathcal G_Q=\left(\frac{\dd\ln H}{\dd\varrho}\right)^{-3}.
\end{equation}
The weighted mean is the inverse cube of the logarithmic growth rate of the proper volume of a fixed coordinate box towards the UV. This rate is independent of the choice of radial coordinate. At a locally AdS fixed point, all three spatial lengths grow at the same logarithmic rate $1/L_{\IR}$, so $\mathcal G_Q=(L_{\IR}/3)^3$. Restoring the partition-dependent factor recovers eq.~\eqref{eq:entanglement-geometric-mean}. In an anisotropic IR geometry the three rates differ, but their sum sets the overall IR length scale measured by $\mathcal G_Q$. The same cancellation in $d$ spatial dimensions gives $\mathcal G_Q=\kappa_V^{-d}$ for the corresponding homogeneous strip area constructions with positive spatial exponents.

The general relation derived above has a particularly interesting implication for the strip $c$-functions. For locally AdS IR geometries, the strip $c$-functions approach constants at large widths, as expected from the emergent conformal symmetry in the IR. At anisotropic critical points, however, the $c$-functions along some spatial directions can grow indefinitely, while those along other directions can decay to zero. It is then natural to ask whether a combination of these $c$-functions can still approach a finite value characteristic of the IR fixed point.

The weights introduced above also cancel the scale dependence of the $c$-functions themselves. Since $\widehat c_i(\bar L)\sim C_{c,i}\bar L^{3-p_i}$ and $\sum_i w_i(3-p_i)=0$, for strips of equal width we obtain
\begin{equation}\label{eq:weighted-c-limit}
 \lim_{\bar L\to\infty}\prod_i
   \left[\frac{\widehat c_i(\bar L)}{\mathcal K_{c,i}}\right]^{w_i}
 =\kappa_V^{-3}.
\end{equation}
Thus, although the individual $c$-functions can grow or decay at an anisotropic fixed point, their weighted geometric mean, after normalization by $\mathcal K_{c,i}$, approaches a finite positive constant determined solely by the local IR geometry. This provides an entanglement-based characterization of anisotropic IR fixed points even when the conventional strip $c$-functions have no finite nonzero IR limit.\footnote{The existence of a finite IR limit does not imply that this combination is a central charge or that it is monotonic along the RG flow.}

For the critical backgrounds of the Weyl--$Z_2$ model we evaluate $27\mathcal G_Q$, normalized so that it equals unity in unit-radius AdS when the factors appropriate to that fixed point are divided out. Using the IR coefficients in Table~\ref{tab:critical-strip-coefficients}, we obtain approximately $1.088$ for both Weyl--Critical backgrounds on Paths~I and~II and $1.232$ for the symmetric Double-Critical background, separately for each of the three entanglement quantities. Although the two Weyl--Critical backgrounds have different coefficients along the principal axes, their weighted combinations give the same volume growth rate within the precision of the table. For the Double-Critical background the result also agrees with that obtained directly from the IR metric coefficients given in Appendix~\ref{AppendixB1}. In Section~\ref{sec:criticaltest} we examine how the weighted relation is approached in finite-width calculations using the complete bulk backgrounds.

\par\vspace{0.8em}
\noindent {\bf $\bullet$ Dependence on strip orientation at criticality}
\par\nobreak\vspace{0.5em}

When the spatial scaling exponents differ, the long-distance entanglement of strips with different orientations can differ in both its scaling power and leading coefficient. As in the previous subsection, we consider strips whose normal vectors lie in the $y$--$z$ plane. At symmetric double criticality, $\alpha_y=\alpha_z$ and exchange symmetry implies $a_y=a_z$. The factor $F_\theta$ in eq.~\eqref{eq:angular} is therefore unity. At leading order, the entanglement is independent of the strip orientation within this plane, even though its scaling with the strip width differs from that for strips normal to the $x$ axis.

A different situation arises at a Weyl--Critical point, where $\alpha_y=\alpha_S<1=\alpha_z$. As one moves deeper into the IR, the two terms in the square root in eq.~\eqref{eq:angular-wall} grow at different rates. At any fixed angle $0\leq\theta<\pi/2$, however close to the $y$ axis, the term $\cos^2\theta/(a_z\bar r^2)$ eventually dominates over $\sin^2\theta/(a_y\bar r^{2\alpha_S})$. The radial area is then $\cos\theta$ times the corresponding radial area for a strip along $z$, and the leading relation between width and turning radius is governed by the $z$-axis scaling. It follows that
\begin{equation}\label{eq:WCangular}
 \begin{aligned}
 \widehat c(\theta;\bar L)
 &\sim C_{c,z}\cos^{2+\alpha_S}\theta\,\bar L^{1-\alpha_S},\\
 \widehat E_W(\theta;\eta,\bar d)
 &\sim\CE{z}(\eta)\cos^{2+\alpha_S}\theta\,\bar d^{-(1+\alpha_S)},\\
 \GMhat(\theta;\bar l)
 &\sim\CGM{z}\cos^{2+\alpha_S}\theta\,\bar l^{-(1+\alpha_S)}.
 \end{aligned}
\end{equation}
For a fixed nonzero projection of the strip normal along $z$, the large-width powers are identical to those of a strip along $z$; only their coefficients vary with the angle. These results for EWCS apply when the wedge is connected. At $\theta=\pi/2$, however, the projection along $z$ vanishes and the term associated with $y$ alone determines the scaling. Along this critical axis we have
\begin{equation}\label{eq:WC-y-endpoint}
 \begin{aligned}
 \widehat c_y(\bar L)&\sim C_{c,y}\bar L^{2-2/\alpha_S},\\
 \ehat{y}(\eta,\bar d)&\sim\CE{y}(\eta)\bar d^{-2/\alpha_S},\\
 \GMhat_y(\bar l)&\sim\CGM{y}\bar l^{-2/\alpha_S}.
 \end{aligned}
\end{equation}
Thus, for $0<\alpha_S<1$, the $c$-function grows with width at any fixed oblique angle in this plane, but decays for a strip whose width is exactly along $y$. The EWCS and genuine multi-entropy also have different decay powers in these two cases.

An interesting feature of the anisotropic IR geometry is that the strip width required to observe the asymptotic scaling behavior depends strongly on the strip orientation. This can be understood from the two terms in eq.~\eqref{eq:angular-wall}, which have different radial scaling powers even within the IR geometry. The radial scale at which these two terms become comparable is
\begin{equation*}
 \bar r_\times=\left(\frac{a_y\cos^2\theta}{a_z\sin^2\theta}
                  \right)^{1/[2(1-\alpha_S)]}.
\end{equation*}
For any fixed angle $0<\theta<\pi/2$, sufficiently wide strips probe the region $\bar r\ll\bar r_\times$, where the $z$ term dominates and the entanglement exhibits the $z$-like scaling behavior. However, as the strip normal approaches the $y$ axis, $\bar r_\times$ tends to zero. The strip must therefore be increasingly wide to probe sufficiently deep into the IR for the $z$-like scaling to emerge.

Consequently, even at very large but finite widths, the entanglement of strips whose normals are sufficiently close to the $y$ axis can still differ substantially from its asymptotic behavior at fixed orientation. This explains the nonuniform convergence of the angular profile to its large-width limit near $\theta=\pi/2$. Appendix~\ref{AppendixA3} derives the corresponding width scales and gives the integrals used in Figure~\ref{fig:path}.

In the following section, we use these geometric relations to study how the two independently tunable sectors of the holographic Weyl--$Z_2$ semimetal change long-distance entanglement within and across topological phases.

%% file: Sections/Section4.tex
\section{Long-distance entanglement in the holographic Weyl--$Z_2$ semimetal}
\label{Section4}

In Section~\ref{Section3}, we showed that the IR geometry fixes the scaling laws of entanglement at large distances, while the leading coefficients can also depend on the geometry at shorter length scales. In the holographic Weyl--$Z_2$ semimetal, the two topological sectors introduce preferred spatial directions, taken here to be along $z$ and $y$, respectively. Since both sectors backreact on the same geometry, tuning either one can affect entanglement along all three axes.

We first study how tuning the two sectors changes entanglement along these directions within a noncritical phase and at the critical points. We then compare entanglement with the two anomalous Hall responses and examine how the relations derived in the IR are approached as the strip widths increase.

\subsection{Universality and anisotropy in noncritical phases}
\label{sec:matched-geometry}

The four noncritical phases have locally AdS IR geometries, with the same scaling exponents but generally different AdS radii. This allows us to examine how the geometric means differ between phases and how the entanglement coefficients along different spatial directions respond to changes in the two tuning parameters within a given phase.

\par\vspace{0.8em}
\noindent{\bfseries $\bullet$ The overall scale of long-distance entanglement}\par\nobreak
\par\nobreak\vspace{0.5em}

For a locally AdS IR geometry, we obtained in Section~\ref{sec:universal-directional}
\begin{equation}
 \label{eq:noncritical-amplitudes}
  Q_i=\mathcal Q\,q_i,\qquad
 \mathcal Q=(Q_xQ_yQ_z)^{1/3}=k_Q L_{\IR}^3,\qquad
 q_i=\frac{\sqrt{a_ja_k}}{a_i}.
\end{equation}
Here $i,j,k$ are distinct axes. The strip $c$-function, connected EWCS and $\GMthree$ have different values of $k_Q$ but the same $q_i$.

For the couplings in Section~\ref{Section2.1}, the two scalar potentials are identical. In a noncritical phase the scalar of a topologically nontrivial sector vanishes in the IR, while that of a trivial sector approaches the nonzero minimum of its potential. Each trivial sector therefore contributes equally to the change in the IR curvature. As shown in Table~\ref{tab:phase-entanglement-mean}, $\mathcal Q$ increases with the number of nonzero Hall responses. Weyl--Trivial and Trivial--$Z_2$ have the same $\mathcal Q$ despite having different nonvanishing Hall responses.

\begin{table}[!htbp]
\centering\small
\begin{tabular}{lccc}
\toprule
Phase & \makecell{Number of Nonzero\\ Hall responses} & $a_r$ & $\mathcal Q/k_Q=L_{\IR}^3$\\
\midrule
Weyl--$Z_2$ & 2 & $1$ & $1$\\
Weyl--Trivial & 1 & $19/4$ & $(4/19)^{3/2}$\\
Trivial--$Z_2$ & 1 & $19/4$ & $(4/19)^{3/2}$\\
Trivial--Trivial & 0 & $17/2$ & $(2/17)^{3/2}$\\
\bottomrule
\end{tabular}
\caption{IR geometric mean of the three principal coefficients in units of the UV coefficient \(k_Q\) for the same partition, classified by the number of nonzero Hall responses in the four noncritical phases.}
\label{tab:phase-entanglement-mean}
\end{table}

\par\vspace{0.8em}
\noindent{\bfseries $\bullet$ Redistribution among} the three axes\par\nobreak
\par\nobreak\vspace{0.5em}

The normalized coefficients $q_i$ describe how entanglement is distributed among the three spatial directions. Since $q_xq_yq_z=1$, an increase in one coefficient requires a decrease in at least one other. We examine this redistribution by increasing $\mu_{Z_2}$ along Paths~I and~II in Figure~\ref{fig:model-phase} at zero temperature and $\rho=1$. The two paths have fixed $\mu_{\mathrm W}=0.1$ and $0.3$, respectively. Comparing them at the same $\mu_{Z_2}$ isolates the effect of varying $\mu_{\mathrm W}$.

\begin{figure}[!htbp]
\centering

\begin{minipage}[t]{0.49\linewidth}
    \centering
    \makebox[\linewidth][l]{(a)}
    \includegraphics[width=\linewidth]{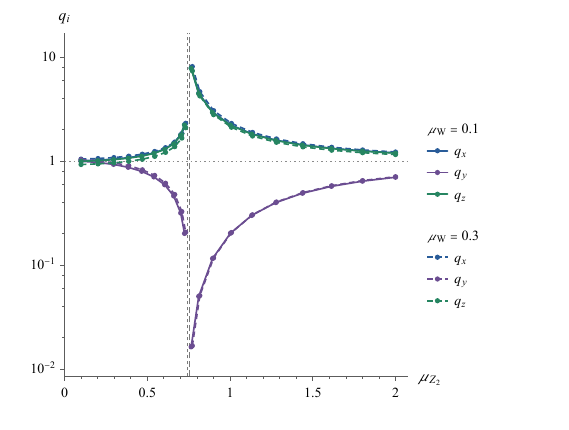}
\end{minipage}
\hfill
\begin{minipage}[t]{0.49\linewidth}
    \centering
    \makebox[\linewidth][l]{(b)}
    \includegraphics[width=\linewidth]{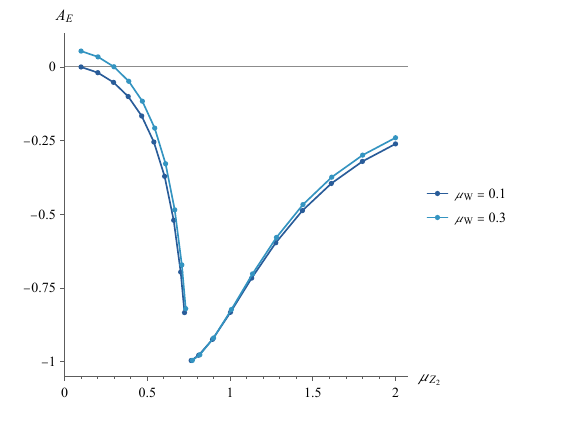}
\end{minipage}

\caption{(a) Normalized entanglement coefficients $q_i$ and (b) axial asymmetry $A_E$ as functions of $\mu_{Z_2}$ at $\rho=1$. Paths~I and~II ($\mu_{\mathrm W}=0.1$ and $0.3$, respectively) are shown by solid and dashed curves in (a) and by dark and light blue curves in (b). The horizontal lines indicate $q_i=1$ in (a) and $A_E=0$ in (b). The vertical lines in (a) mark the respective critical points separating the Weyl--$Z_2$ and Weyl--Trivial branches. The critical points obey different scaling laws and are excluded.}
\label{fig:entanglement-readouts}
\end{figure}

As $\mu_{Z_2}$ increases along either path in Figure~\ref{fig:entanglement-readouts}(a), $q_y$ decreases in the Weyl--$Z_2$ phase, while $q_x$ and $q_z$ increase by nearly the same fraction. All three trends reverse in the Weyl--Trivial phase. Since $\mathcal Q$ is fixed within each phase, the fractional changes in $q_i$ and $Q_i$ are identical. Taking the logarithm of eq.~\eqref{eq:noncritical-amplitudes} and comparing two backgrounds in the same phase gives

\begin{equation}
 \label{eq:metric-response-decomposition}
 \delta\ln q_i=\delta\ln Q_i
 =\tfrac12\delta\ln a_j+\tfrac12\delta\ln a_k
 -\delta\ln a_i.
\end{equation}

In both intervals on Path~I listed in Table~\ref{tab:geometry-contributions}, the change in $a_y$ gives the largest contribution. On the Weyl--$Z_2$ branch, $a_y$ increases with $\mu_{Z_2}$. This increases the width of a strip normal to $y$ in the isotropic IR coordinates and hence reduces $Q_y$. For strips normal to $x$ or $z$, $a_y$ enters through the transverse area with the same weight in both cases. On the Weyl--Trivial branch $a_y$ decreases with $\mu_{Z_2}$, reversing these effects.

At fixed $\mu_{Z_2}$ in the Weyl--$Z_2$ phase, increasing $\mu_{\mathrm W}$ raises $Q_y$ and lowers $Q_z$, as shown in Table~\ref{tab:common-mass-full}. The relative magnitudes of $Q_y$ and $Q_z$ can be characterized by the signed asymmetry
\begin{equation}
 \label{eq:signed-angular-asymmetry}
 A_E=\frac{\CE{y}-\CE{z}}{\CE{y}+\CE{z}}
     =\frac{q_y-q_z}{q_y+q_z}.
\end{equation}

At $\rho=1$ and $\mu_{Z_2}=\mu_{\mathrm W}$, exchange symmetry gives $a_y=a_z$, so that $A_E=0$ and the leading entanglement coefficient is independent of the strip orientation in the $y$--$z$ plane. Figure~\ref{fig:entanglement-readouts}(b) shows that on Path~II, $A_E$ changes from positive to negative as $\mu_{Z_2}$ increases through $0.3$. Thus the ordering reverses from $Q_y>Q_z$ to $Q_y<Q_z$ within the Weyl--$Z_2$ phase, while the geometric mean and the scaling exponents remain unchanged.

\par\vspace{0.8em}
\noindent{\bfseries $\bullet$ The transverse direction}\par\nobreak
\par\nobreak\vspace{0.5em}

In Figure~\ref{fig:entanglement-readouts}(a), $q_x$ remains the largest of the three coefficients along both paths, even when the ordering of $q_y$ and $q_z$ reverses. The fixed geometric mean alone does not imply this ordering.

For the matter fields in our model, $T^i{}_i-T^x{}_x\geq0$ for $i=y,z$. With the same UV normalization of the spatial coordinates, the Einstein equations then give $a_y,a_z\geq a_x$. \footnote{Write $g_{ii}=e^{2B_i}$ in the physical boundary coordinates and define $D_i=B_i-B_x$ and $\mathcal J=\sqrt{-g_{tt}g_{xx}g_{yy}g_{zz}}$. With dots denoting derivatives with respect to outward proper distance, $\partial_\varrho(\mathcal J\dot D_i) =-\mathcal J(T^i{}_i-T^x{}_x)/2\leq0$. At a regular AdS end $\mathcal J\dot D_i$ vanishes in the IR. Hence $\dot D_i\leq0$ and $D_i(\IR)=\tfrac12\ln(a_i/a_x)\geq D_i(\UV)=0$.} A strip normal to $x$ therefore has the smallest effective IR width and the largest transverse area per unit boundary area. For each of the three quantities,
\begin{equation}\label{eq:order}
 Q_x\geq\max(Q_y,Q_z).
\end{equation}
\FloatBarrier

\subsection{Entanglement at anisotropic critical points}
\label{sec:hallscan}
\label{sec:width-scan}

At the critical points of this model, the IR scaling exponents change and the entanglement along different axes can obey different power laws. We first examine this change by varying the strip width, and then test the universal relation derived for critical IR geometries in Section~\ref{sec:critical-scaling}.

\par\vspace{0.8em}
\noindent{\bfseries $\bullet$ The dependence on strip width}\par\nobreak
\par\nobreak\vspace{0.5em}

\begin{figure}[!htbp]
\centering
\includegraphics[width=0.84\linewidth]{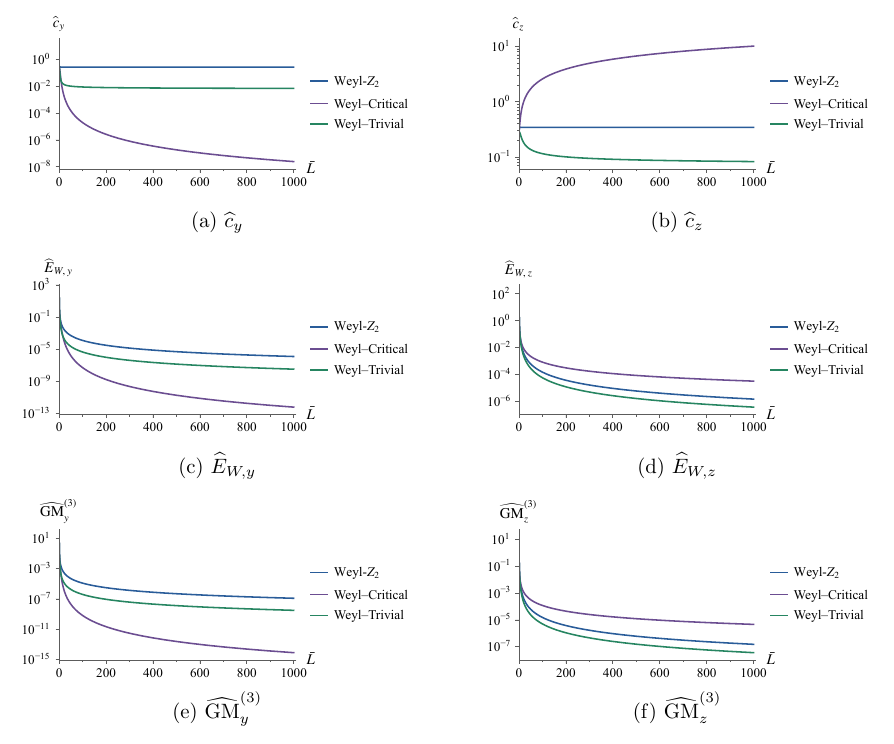}
\caption{Strip $c$-function (a,b), EWCS (c,d) and $\GMthree$ (e,f) on Path~I for strip normals along $y$ (left) and $z$ (right). The Weyl--$Z_2$, Weyl--Critical and Weyl--Trivial backgrounds have $\mu_{Z_2}=0.4$, $\mu_{Z_2,c}^{\mathrm I}$ and $1$, respectively. The individual strip width is $\bar L=2\bar d=\bar l$.}
\label{fig:width-scan-mass-comparison}
\par\medskip
\begingroup
\makeatletter
\def\@captype{table}
\makeatother
\centering\small
\begin{tabular}{llcc}
\toprule
IR background & Normal & $\widehat c_i$ & $\ehat{i}$ and $\GMhat_i$ \\
\midrule
Noncritical & $y,z$ & $c_i$ & $\bar L^{-2}$ \\
Weyl--Critical & $y$ & $\bar L^{2-2/\alpha_S}$ & $\bar L^{-2/\alpha_S}$ \\
Weyl--Critical & $z$ & $\bar L^{1-\alpha_S}$ & $\bar L^{-(1+\alpha_S)}$ \\
\bottomrule
\end{tabular}
\caption{Large-width scaling in Figure~\ref{fig:width-scan-mass-comparison}. At the Weyl--Critical point, the IR spatial exponents are $(1,\alpha_S,1)$ with $\alpha_S\simeq0.4073$.}
\label{tab:width-scaling}
\endgroup
\end{figure}

We consider three backgrounds on Path~I of Figure~\ref{fig:model-phase}: one in the Weyl--$Z_2$ phase, one at the Weyl--Critical point and one in the Weyl--Trivial phase. Figure~\ref{fig:width-scan-mass-comparison} shows the $c$-function, EWCS and genuine multi-entropy for strips with normals along $y$ and $z$. We compare the three quantities at the same individual strip width $\bar L=2\bar d=\bar l$, as specified in Section~\ref{sec:entanglement-observables}. For each background we calculate all three quantities in the same bulk geometry, using the matched IR expansion when a turning radius lies below the matching radius.

At small widths, the bulk surfaces mainly probe the vicinity of the AdS boundary, and the leading behavior is the same in all three backgrounds. At large widths in the two noncritical phases, the $c$-functions approach finite constants and EWCS and genuine multi-entropy decay as the inverse square of the strip separation or width, respectively. As in the single-sector holographic Weyl semimetal \cite{Chen2026}, the leading coefficients differ with the orientation of the strips, but here they can be changed by tuning either of the two sectors.

The curves at criticality are qualitatively different. As shown in Appendix~\ref{AppendixB1}, the two paths reach their Weyl--Critical points at different values of $\mu_{Z_2}$ but have the same IR spatial scaling exponents $(\alpha_x,\alpha_y,\alpha_z)=(1,\alpha_S,1)$, with $\alpha_S\simeq0.4073$. As explained in Section~\ref{sec:critical-scaling}, the decay exponent for strips normal to $i$ is $\nu_i=(\alpha_j+\alpha_k)/\alpha_i$. In the critical IR region, a fixed coordinate interval along $y$ shrinks more slowly towards the IR than one along $x$ or $z$. For strips normal to $z$, the transverse area therefore shrinks more slowly than in a locally AdS geometry. For strips normal to $y$, both transverse directions retain the AdS exponents, but the turning radius decreases faster with increasing width because $\alpha_y<1$. This explains why EWCS and genuine multi-entropy decay more slowly along $z$ and faster along $y$ than in the noncritical phases. The same change of scaling accounts for the growth of $\widehat c_z$ and the decay of $\widehat c_y$ at large widths in Figure~\ref{fig:width-scan-mass-comparison}. Recall that the $c$-function includes a factor of $\bar L^3$ multiplying the width derivative of the strip entropy, so its growth here reflects slower long-distance decay of the width-dependent entropy term, rather than growth of EWCS or genuine multi-entropy. The analytic powers are listed in Table~\ref{tab:width-scaling}.

\FloatBarrier

\par\vspace{0.8em}
\noindent{\bfseries $\bullet$ The weighted geometric mean at criticality}\par\nobreak
\phantomsection\label{sec:criticaltest}
\par\nobreak\vspace{0.5em}

Although the $c$-functions at criticality do not all approach constants, Section~\ref{sec:critical-scaling} predicts a finite weighted geometric mean that measures the inverse cube of the logarithmic growth rate of the proper spatial volume with radial proper distance in the IR, up to a normalization. We now test this relation using the three entanglement quantities calculated at finite strip widths.

The two Weyl--Critical solutions have the same local IR geometry but different relative spatial scales, so their weighted means should agree even when their individual coefficients differ. We also consider the symmetric Double-Critical solution at $\rho=1$ and $\mu_{\mathrm W}=\mu_{Z_2}\simeq0.9088$, with exponents $(\alpha_x,\alpha_y,\alpha_z)=(1,\alpha_D,\alpha_D)$ and $\alpha_D\simeq0.4096$, to test the relation for a different IR geometry.

For each of the three entanglement quantities at a common strip width $\bar L=2\bar d=\bar l$, we define
\begin{equation}
 \label{eq:weighted-test}
 \mathcal V_Q(\bar L)=27\prod_{i=x,y,z}
 \left[\frac{P_{Q,i}(\bar L)}{\mathcal K_{Q,i}}\right]^{w_i},
 \qquad
 (P_{c,i},P_{E,i},P_{\mathrm{GM},i})
 =\big(\widehat c_i,\bar d^{\nu_i}\ehat{i},
             \bar l^{\nu_i}\GMhat_i\big).
\end{equation}
Dividing by the factors $\mathcal K_{Q,i}$ in eq.~\eqref{eq:common-ir-kernels} removes the dependence on the choice of quantity and partition. Each weight $w_i=\alpha_i/\sum_j\alpha_j$ gives the fraction of the spatial volume exponent due to axis $i$. With these weights the growth of the strip $c$-function along some axes cancels its decay along the others. For the EWCS and $\GMthree$, the powers of $\bar d$ and $\bar l$ remove the leading decay along each axis separately.

\begin{figure}[!htbp]
\centering
\begin{minipage}[t]{0.49\linewidth}
    \centering
    \makebox[\linewidth][l]{(a)}\par
    \includegraphics[width=\linewidth]{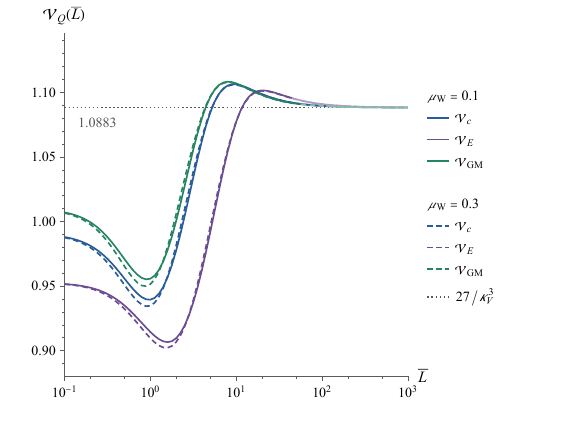}
\end{minipage}\hfill%
\begin{minipage}[t]{0.49\linewidth}
    \centering
    \makebox[\linewidth][l]{(b)}\par
    \includegraphics[width=\linewidth]{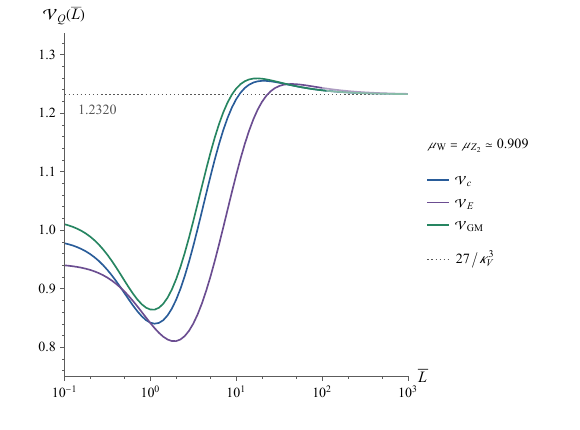}
\end{minipage}
\caption{Weighted products $\mathcal V_Q(\bar L)$ for (a) the two Weyl--Critical solutions and (b) the symmetric Double-Critical solution. In (a), solid and dashed curves correspond to Paths~I and~II, respectively. Horizontal dotted lines mark the IR predictions $27/\kappa_V^3$. In both panels, lighter segments indicate where the matched IR expansion is used beyond the numerical grid.}
\label{fig:weighted}
\end{figure}

Figure~\ref{fig:weighted} shows that all three weighted products approach the same IR limit for the two Weyl--Critical backgrounds, $27/\kappa_V^3\simeq1.0883$, despite their different individual entanglement coefficients. For the symmetric Double-Critical background, the corresponding limit is $1.2320$. Both values agree with the predictions obtained directly from the respective IR geometries.

Thus the two-strip and tripartite constructions recover the same IR information as the strip $c$-function. The different limits for Weyl--Critical and Double-Critical reflect the different logarithmic rates of spatial volume growth of their IR geometries. The approach to the limits need not be monotonic.

\FloatBarrier

\par\vspace{0.8em}
\noindent{\bfseries $\bullet$ Angular dependence near the transition}\par\nobreak
\phantomsection\label{sec:single}
\par\nobreak\vspace{0.5em}

\begin{figure}[!htbp]
\centering
\begin{minipage}[t]{0.49\linewidth}
    \centering
    \makebox[\linewidth][l]{(a)}\par
    \includegraphics[width=\linewidth]{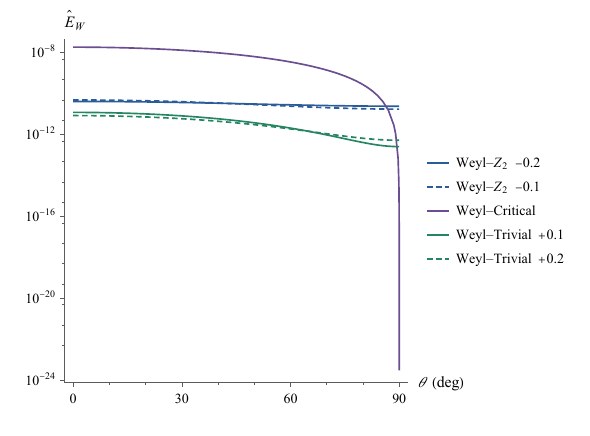}
\end{minipage}\hfill%
\begin{minipage}[t]{0.49\linewidth}
    \centering
    \makebox[\linewidth][l]{(b)}\par
    \includegraphics[width=\linewidth]{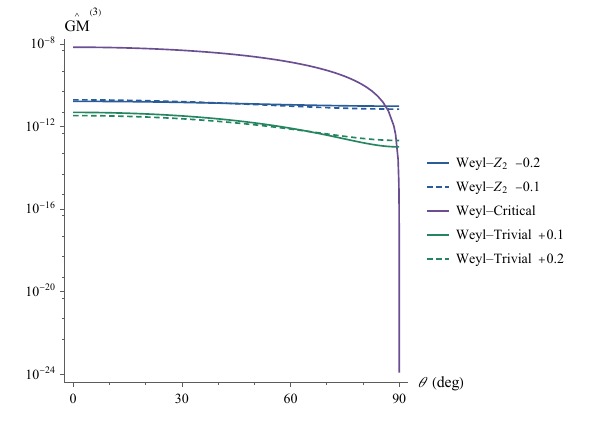}
\end{minipage}
\par\vspace{0.6ex}
\begin{minipage}[t]{0.49\linewidth}
    \centering
    \makebox[\linewidth][l]{(c)}\par
    \includegraphics[width=\linewidth]{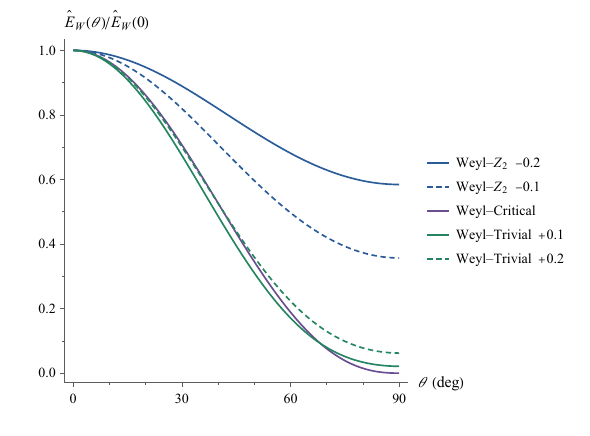}
\end{minipage}\hfill%
\begin{minipage}[t]{0.49\linewidth}
    \centering
    \makebox[\linewidth][l]{(d)}\par
    \includegraphics[width=\linewidth]{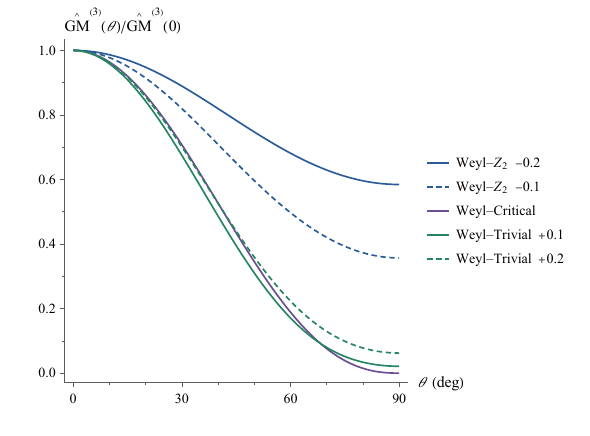}
\end{minipage}
\caption{Angular profiles of the EWCS (a,c) and $\GMthree$ (b,d) in the IR scaling geometries along Path~I. The angle $\theta$ is measured from the $z$ axis. The numbers in the legends denote $\mu_{Z_2} -\mu_{Z_2,c}^{\mathrm I}$. The lower panels are normalized to the corresponding values at $\theta=0$.}
\label{fig:path}
\end{figure}

How does the difference between the two axial directions appear at intermediate angles? Near the transition the angular dependence can reflect changes in both the decay powers and the relative spatial scales. Figure~\ref{fig:path} shows the angular dependence of the EWCS and $\GMthree$ as the strip normal rotates from $z$ to $y$ for the Weyl--Critical and neighboring noncritical backgrounds on Path~I.

\FloatBarrier

In either noncritical phase, $Q_y/Q_z$ fixes the normalized angular profile in the $y$--$z$ plane. Since the EWCS and $\GMthree$ share this ratio, their profiles in Figure~\ref{fig:path}(c,d) coincide after normalization to the value along $z$. The contrast between the two axes increases as we approach the transition from either side.

At the Weyl--Critical point, the large-width decay power is the same as that along $z$ for any fixed $\theta<\pi/2$. Only a strip normal to $y$ has the $y$-axis power. The crossover scale derived in Appendix~\ref{AppendixA3} diverges as $\theta$ approaches $\pi/2$. Hence even at very large finite widths the critical curves retain a crossover near the $y$ axis.

At the symmetric Double-Critical point, exchange symmetry makes the leading entanglement independent of orientation in the $y$--$z$ plane. The decay power within this plane still differs from that along $x$.

\FloatBarrier

\subsection{Entanglement and anomalous Hall transport}
\label{sec:trivial-sector}
\label{sec:equalhall}

The results in Section~\ref{sec:matched-geometry} show that tuning the $Z_2$ sector in the Weyl--Trivial phase still redistributes entanglement among the three spatial directions, although its Hall response has vanished. We now investigate the origin of this effect and ask whether the two anomalous Hall responses determine the relative strengths of long-distance entanglement.

\par\vspace{0.8em}
\noindent{\bfseries $\bullet$ After the $Z_2$ Hall response vanishes}\par\nobreak
\par\nobreak\vspace{0.5em}

\begin{figure}[!htbp]
\centering
\begin{minipage}[t]{0.49\linewidth}
    \centering
    \makebox[\linewidth][l]{(a)}\par
    \includegraphics[width=\linewidth]{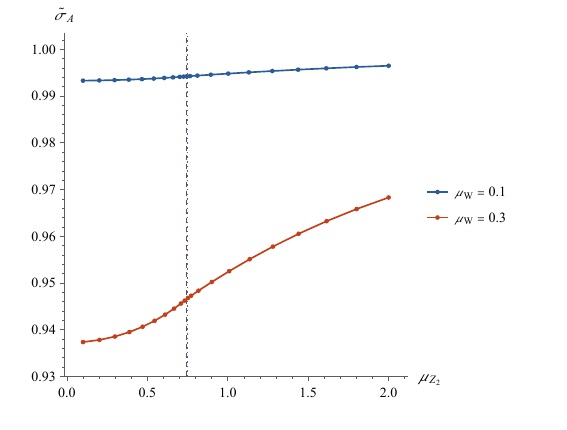}
\end{minipage}\hfill%
\begin{minipage}[t]{0.49\linewidth}
    \centering
    \makebox[\linewidth][l]{(b)}\par
    \includegraphics[width=\linewidth]{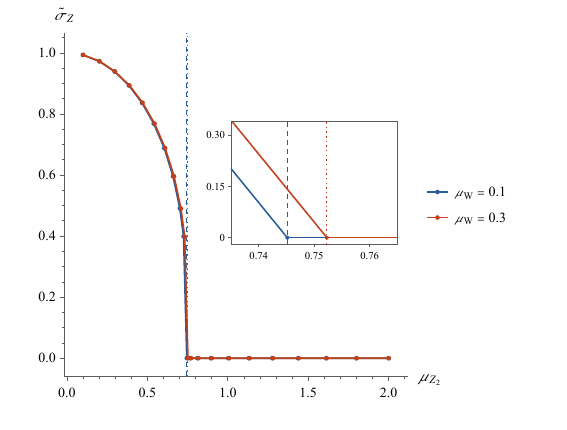}
\end{minipage}
\caption{Normalized anomalous Hall responses (a) $\tilde\sigma_A$ (Weyl) and (b) $\tilde\sigma_Z$ ($Z_2$) along Paths~I and~II. The vertical lines mark the critical points. The inset in (b) shows the difference between the critical values of $\mu_{Z_2}$ on the two paths.}
\label{fig:coupledreadouts}
\end{figure}

To see whether tuning the $Z_2$ sector also affects the surviving Weyl Hall response, we compare the two responses in Figure~\ref{fig:coupledreadouts} along the same paths as in Figure~\ref{fig:entanglement-readouts}. On both paths, $\tilde\sigma_Z$ vanishes at the transition. As shown in the inset of Figure~\ref{fig:coupledreadouts}(b), increasing $\mu_{\mathrm W}$ shifts the $Z_2$ transition to a larger value of $\mu_{Z_2}$. In the Weyl--Trivial phase, increasing $\mu_{Z_2}$ raises $\tilde\sigma_A$ even at fixed $\mu_{\mathrm W}$, while entanglement becomes stronger along $y$ and weaker along $x$ and $z$.

Throughout the Weyl--Trivial phase, the $Z_2$ axial field vanishes in the IR and $\phi_2$ approaches the same minimum of its potential. Varying the boundary source of $\phi_2$ still changes its profile at intermediate radii. Through the backreaction on the metric, this changes the IR value of the Weyl axial field in the physical boundary coordinates, as well as the relative spatial scales $a_i$. The IR AdS radius remains fixed.

In Appendix~\ref{AppendixB1}, we compare the two paths at common values of $\mu_{Z_2}$. For the same increase in $\mu_{\mathrm W}$, the changes in $\tilde\sigma_A$, $Q_y$ and $Q_z$ depend on $\mu_{Z_2}$. On the sampled rectangles the effects of the two sources on these quantities are therefore nonadditive.

\FloatBarrier

\par\vspace{0.8em}
\noindent{\bfseries $\bullet$ Entanglement at fixed Hall responses}\par\nobreak
\par\nobreak\vspace{0.5em}

Since $\tilde\sigma_A$ varies along both paths, these comparisons leave open whether the redistribution could be inferred from the surviving Hall response alone. To isolate the information not fixed by Hall transport, we compare backgrounds with the same values of both Hall responses and the same local IR geometry.

\begin{figure}[!htbp]
\centering
\includegraphics[width=0.5\linewidth]{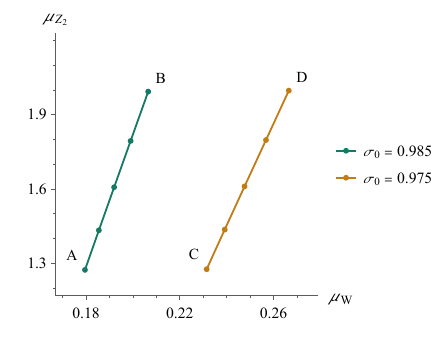}
\caption{Weyl--Trivial backgrounds with $(\tilde\sigma_A,\tilde\sigma_Z)=(\sigma_0,0)$ in the plane of the two source ratios. Lines join backgrounds with the same $\sigma_0$.}
\label{fig:equalhall-sequences}
\par\medskip
\begingroup
\makeatletter
\def\@captype{table}
\makeatother
\centering\small
\begin{tabular}{ccc}
\toprule
Fixed values of $(\tilde\sigma_A,\tilde\sigma_Z)$ & Endpoints & $Q_y/Q_z$ \\
\midrule
$(0.985,0)$ & A $\to$ B & $0.254\ \to\ 0.594$\\
$(0.975,0)$ & C $\to$ D & $0.259\ \to\ 0.605$\\
\bottomrule
\end{tabular}
\caption{Ratio of the two axial coefficients at the endpoints in Figure~\ref{fig:equalhall-sequences}. The same ratio holds for the strip $c$-function, connected EWCS and $\GMthree$.}
\label{tab:equal}
\endgroup
\end{figure}

In the Weyl--Trivial phase, $\tilde\sigma_Z=0$ and $\mathcal Q$ is fixed. As we increase $\mu_{Z_2}$, we adjust $\mu_{\mathrm W}$ to hold $\tilde\sigma_A$ fixed along each sequence in Figure~\ref{fig:equalhall-sequences}. We compare $Q_y/Q_z$ at the two endpoints of each sequence, since this ratio measures the relative strength along the two axes for all three partitions.

\FloatBarrier

For both pairs of endpoints in Table~\ref{tab:equal}, $Q_y/Q_z$ more than doubles. From A to B and from C to D, $Q_z/Q_x$ remains nearly constant. Varying the two sources at fixed Hall responses thus changes mainly the strength along $y$ relative to the other two directions. In the Trivial--Trivial phase, unequal source ratios can likewise lift the degeneracy between $Q_y$ and $Q_z$ even though both Hall responses vanish throughout the phase.

The Hall responses probe the IR values of the axial fields in the physical boundary coordinates. The ratio $Q_y/Q_z=(a_z/a_y)^{3/2}$ measures how lengths along $y$ and $z$ are rescaled relative to each other between the UV and the IR. The two Hall responses leave this relative rescaling undetermined even for a given local IR geometry.

\FloatBarrier

\subsection{Relations among entanglement quantities at finite widths}
\label{sec:finite-width-test}

So far we have mainly considered the leading long-distance behavior. At fixed strip orientation, the ratios of the three leading coefficients are determined by the IR scaling exponents and the region shapes. We now investigate how these relations are approached as the strip width increases, since the different bulk surfaces and networks can probe different radial regions at finite widths.

We again consider backgrounds A and B in Table~\ref{tab:equal}, which have the same Hall responses and local IR geometry but different values of $Q_y/Q_z$. To see whether the two backgrounds can also be distinguished at finite widths for a given orientation, we compare the EWCS and $\GMthree$ with the strip $c$-function at equal strip widths using the ratios $R_{E,i}$ and $R_{\mathrm{GM},i}$ defined in eq.~\eqref{eq:finite-partitions}. At both ends of the flow the geometry is locally AdS. The factors $\bar d^2$ and $\bar l^2$ remove the leading inverse-square decay, and the AdS radius cancels from each ratio. Thus each ratio has the same UV and IR limits even though the two radii differ.

\begin{figure}[!htbp]
\centering
\begin{minipage}[t]{0.49\linewidth}
    \centering
    \makebox[\linewidth][l]{(a)}\par
    \includegraphics[width=\linewidth]{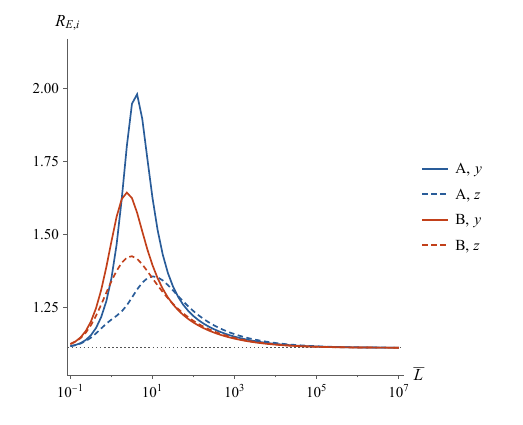}
\end{minipage}\hfill%
\begin{minipage}[t]{0.49\linewidth}
    \centering
    \makebox[\linewidth][l]{(b)}\par
    \includegraphics[width=\linewidth]{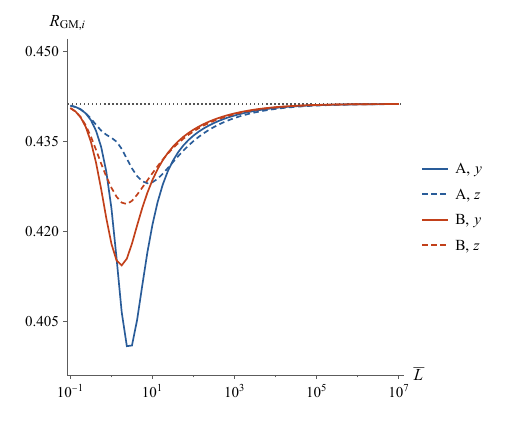}
\end{minipage}
\par\vspace{0.6ex}
\begin{minipage}[t]{0.49\linewidth}
    \centering
    \makebox[\linewidth][l]{(c)}\par
    \includegraphics[width=\linewidth]{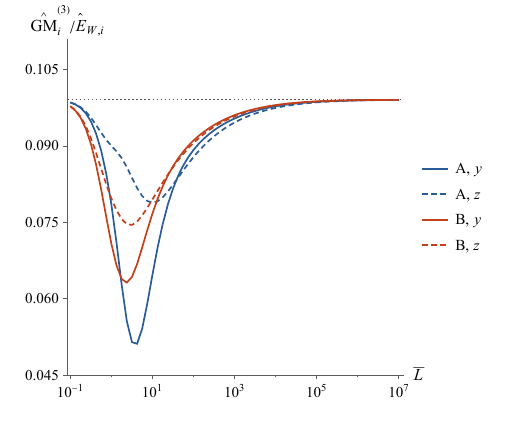}
\end{minipage}
\caption{Ratios (a) $R_{E,i}$, (b) $R_{\mathrm{GM},i}$ and (c) $\GMhat_i/\ehat{i}=R_{\mathrm{GM},i}/(4R_{E,i})$ in backgrounds A and B at $\bar L=2\bar d=\bar l$. Solid and dashed curves correspond to strip normals along $y$ and $z$, respectively. In each panel, the horizontal dotted line marks the common UV and IR limit.}
\label{fig:parts}
\end{figure}
\FloatBarrier
At intermediate widths, all three ratios in Figure~\ref{fig:parts} depend on the background and the strip orientation. The extremal surfaces and the Y network have different shapes and reach different radial regions even for the same individual strip width. The geometry at intermediate length scales can therefore modify the relative strengths of entanglement for different partitions, even at matched Hall responses.

At large widths, the ratios approach their common IR limits. Direct integration at $\bar L=10^7$ agrees with these limits to within $0.045\%$ for all three ratios on all principal axes of A--D. The agreement between the ratios $Q_y/Q_z$ extracted separately from the $c$-function and EWCS within each background also tests their common dependence on the IR spatial scales. Although the ratios between different entanglement quantities become the same in A and B, the dependence on strip orientation remains different in the two states. At large distances the IR geometry fixes the relations between the three quantities, while the influence of the UV sources on the relative spatial scales survives in their leading coefficients.

\FloatBarrier

%% file: Sections/Section5.tex
\section{Discussion and conclusions}
\label{Section5}

In this work, we have used holography to investigate how universal low-energy physics constrains the spatial organization of long-distance entanglement and how physics at shorter length scales can modify this organization. Even when the local IR geometry is isotropic, long-distance entanglement in the boundary theory can remain anisotropic. For the strip configurations considered here, the IR spatial scaling exponents fix the scaling laws of the entanglement quantities, while their leading coefficients also depend on the relative spatial scales acquired between the UV and the IR. For locally AdS IR geometries, this dependence cancels in the geometric mean of the coefficients along the three principal spatial directions, leaving a quantity proportional to $L_{\IR}^3$ at fixed partition shape and normalization. At anisotropic critical points, a weighted generalization determines the logarithmic growth rate of the bulk spatial volume with respect to proper radial distance. These universal relations hold for the strip $c$-function, the connected entanglement wedge cross section and the tripartite genuine multi-entropy evaluated with the connected Y network.

In the holographic Weyl--$Z_2$ semimetal, tuning the two topological sectors within a noncritical phase redistributes long-distance entanglement among spatial directions while preserving the geometric mean of the leading coefficients. Even after one sector becomes topologically trivial, tuning it still affects entanglement and the Hall response of the other sector through the common bulk geometry. In particular, the ratio of the leading entanglement coefficients along the two preferred axes can change by more than a factor of two between backgrounds with matched values of both anomalous Hall responses and the same local IR geometry. At finite region sizes, the relative strengths of different entanglement quantities also reflect the geometry between the UV and the IR. These results show that entanglement retains information about the quantum state that is not fixed by the two anomalous Hall responses.

Our results raise several questions. Do similar universal relations hold for more general spatial partitions, including cases with competing bulk network configurations? At finite region sizes, what additional information about the geometry between the UV and IR can be obtained from multipartite entanglement beyond that accessible through bipartite entanglement? It would also be interesting to understand whether the universal relations found here follow from more general properties of low-energy scaling theories and whether similar relations exist in quantum many-body systems without a classical gravity dual.

%% file: Appendices.tex
\appendix
\begingroup

\section{Analytic details of long-distance entanglement}
\label{AppendixA}

We derive the large-width expansion of Section~\ref{Section3},
prove that the leading coefficient of $\GMthree$ is positive for the
connected Y network, and obtain the angular crossover scale at the
Weyl--Critical point. We use the normalization of eq.~\eqref{eq:density}
and assume $a_r,a_i,\alpha_i>0$.

\subsection{Large-width expansion and IR dominance}
\label{AppendixA1}

\par\vspace{0.8em}
\noindent{\bfseries $\bullet$ Strip entropy and cross section}\par\nobreak
\par\nobreak\vspace{0.5em}

We first treat the scaling metric in eq.~\eqref{eq:IRmetric} as exact.
For a strip normal to $i$, let $P=H(\bar r_t)$ and
$\xi=\bar r/\bar r_t$. The first integral in Section~\ref{sec:kernels}
gives
\begin{equation}
 \bar L=\frac{2\bar r_t^{-\alpha_i}}{\sqrt{a_ra_i}}
 \int_1^\infty
 \frac{\xi^{-1-\alpha_V-\alpha_i}}{\sqrt{1-\xi^{-2\alpha_V}}}\,\dd\xi
 =D_{\mathrm{RT},i}\bar r_t^{-\alpha_i}.
\end{equation}
With $t=\xi^{-2\alpha_V}$, the integral becomes
$B(s_i,1/2)/(2\alpha_V)$, where $s_i=(\alpha_V+\alpha_i)/(2\alpha_V)$.

At a common radial cutoff $\Lambda$, the strip area and the area of
one straight wall are
\begin{equation*}
 \shat_{\mathrm{strip},i}(\bar L;\Lambda)
 =2\int_{\bar r_t}^{\Lambda}
 \frac{K_i}{\sqrt{1-P^2/H^2}}\,\dd\bar r,
 \qquad
 W_i(\Lambda)=\int_0^\Lambda K_i\,\dd\bar r.
\end{equation*}
We define the finite strip area by subtracting $2W_i(\Lambda)$
before removing the cutoff. In the scaling metric,
$W_i(\Lambda)=\sqrt{a_ja_k/a_r}\,
\Lambda^{\alpha_V-\alpha_i}/(\alpha_V-\alpha_i)$.
At fixed sources this subtraction leaves the width derivative unchanged.
The Hamilton--Jacobi relation then gives
\begin{equation*}
 \frac{\dd\shat_{\mathrm{strip},i}^{\mathrm{fin}}}{\dd\bar L}
 =P=\sqrt{a_xa_ya_z}\,
 D_{\mathrm{RT},i}^{\nu_i+1}\bar L^{-\nu_i-1}.
\end{equation*}
Multiplication by $\bar L^3/2$ gives eq.~\eqref{eq:c-function-ir}.
Integration with respect to $\bar L$ gives the width-dependent term
in eq.~\eqref{eq:strip-entropy-ir}. For a connected wedge, reflection
symmetry places the radial cross section at the midpoint of the gap.
Its area is
\begin{equation*}
 \ehat{i}=\int_{\bar r_t((2\eta+1)\bar d)}^{\bar r_t(\bar d)}
 K_i\,\dd\bar r.
\end{equation*}
Substituting the two turning radii gives eq.~\eqref{eq:coefficients}.

\par\vspace{0.8em}
\noindent{\bfseries $\bullet$ Contributions from outside the IR region}\par\nobreak
\par\nobreak\vspace{0.5em}

In the full geometry, we split the radial integrals at a fixed
$\bar r_0$ in the scaling region.
Consider a smooth branch of connected surfaces with $\bar r_t\to0$.
We use $H=\sqrt{g_xg_yg_z}$ and $K_i=\sqrt{g_{\bar r\bar r}g_jg_k}$
throughout the flow. Since $H$ is bounded away from zero for
$\bar r\geq\bar r_0$ and $K_i/H^2=O(\bar r^{-5})$ near the AdS
boundary, the exterior contribution satisfies
\begin{equation}
 \bar L_{\mathrm{ext}}
 =2P\int_{\bar r_0}^{\infty}
 \frac{K_i\,\dd\bar r}{H^2\sqrt{1-P^2/H^2}}
 =O(P).
\end{equation}

In the IR, we assume that the metric approaches
eq.~\eqref{eq:IRmetric} smoothly, with
$\bar r H'/H\to\alpha_V>0$. After rescaling by $\bar r_t$,
the integrand for $\bar r_t^{\alpha_i}\bar L_{\IR}$ converges
to the scaling integrand above. Near the turning point,
$\bar r H'/H\geq\alpha_V/2$ for sufficiently small $\bar r_0$,
so the integrand is at most $O((\xi-1)^{-1/2})$. For large $\xi$ the
integrand is bounded by a constant times
$\xi^{-1-\alpha_V-\alpha_i}$ up to $\bar r_0/\bar r_t$.
Since $P\sim\sqrt{a_xa_ya_z}\,\bar r_t^{\alpha_V}$, we obtain
\begin{equation*}
 \bar L=D_{\mathrm{RT},i}\bar r_t^{-\alpha_i}[1+o(1)].
\end{equation*}

After subtracting the two straight walls, the exterior area is
\begin{equation}
 2\int_{\bar r_0}^{\infty} K_i
 \left[\frac{1}{\sqrt{1-P^2/H^2}}-1\right]\dd\bar r
 =O(P^2)=o\bigl(\bar r_t^{\alpha_V-\alpha_i}\bigr).
\end{equation}
The exterior region therefore contributes only a subleading correction
to the width-dependent part of the entropy. For a connected wedge at
fixed $\eta$, both endpoints of the cross section enter the IR as
$\bar d\to\infty$. The leading coefficients retain information about
the full flow through the amplitudes $a_i$ in the physical UV coordinates.

\par\vspace{0.8em}
\subsection{Y-network subtraction and positivity}
\label{AppendixA2}
\par\nobreak\vspace{0.5em}

\noindent{\bfseries $\bullet$ Area of the connected network}\par\nobreak

Place the three boundary interfaces at $\bar X_i=-\bar l,0,\bar l$.
In the scaling metric, let $\bar r_t$ be the turning radius of either
side surface and $\bar r_J$ the junction radius. Force balance for equal tensions
gives $P/H(\bar r_J)=\sqrt{3}/2$, where $P=H(\bar r_t)$.
Each side surface passes through its turning point before reaching
the junction. Its horizontal extent is
\begin{equation*}
 \bar l=\left(\int_{\bar r_t}^{\infty}
 +\int_{\bar r_t}^{\bar r_J}\right)|\bar X_i'|\,\dd\bar r
 =D_{Y,i}\bar r_t^{-\alpha_i}.
\end{equation*}
With $t=(\bar r_t/\bar r)^{2\alpha_V}$, the second integral runs
from $t=1$ to $t=3/4$ and contributes
$[B(s_i,1/2)-B_{3/4}(s_i,1/2)]/(2\alpha_V\sqrt{a_ra_i})$
to $D_{Y,i}$.

Writing $\mathcal L_i^{\mathrm{on}}=K_i/\sqrt{1-P^2/H^2}$, we find
\begin{equation}
 \shat_i^{(3)}(\bar l;\Lambda)
 =2\left(\int_{\bar r_t}^{\Lambda}
 +\int_{\bar r_t}^{\bar r_J}\right)\mathcal L_i^{\mathrm{on}}\,\dd\bar r
 +\int_{\bar r_J}^{\Lambda}K_i\,\dd\bar r.
\end{equation}
The width-independent contribution $3W_i(\Lambda)$ cancels
against the corresponding terms in
$\shat_{\mathrm{strip},i}(\bar l)+\tfrac12\shat_{\mathrm{strip},i}(2\bar l)$.
We denote the network area after subtracting $3W_i$ and removing
the cutoff by $\shat_i^{(3),\mathrm{fin}}$.

Under a symmetric variation of the outer endpoints, the three
boundary terms at the moving junction cancel by force balance.
The boundary endpoint of the central arm is fixed. The momenta
at the two outer endpoints have opposite signs, as do their
displacements. Their contributions therefore add, giving
\begin{equation}
 \frac{\dd\shat_i^{(3),\mathrm{fin}}}{\dd\bar l}
 =2P
 =2\sqrt{a_xa_ya_z}\,D_{Y,i}^{\nu_i+1}\bar l^{-\nu_i-1}.
\end{equation}
After rescaling $\bar r=\bar r_t\xi$, the subtracted area is
proportional to $\bar r_t^{\alpha_V-\alpha_i}$ and hence vanishes
as $\bar l\to\infty$. Integrating the width derivative gives
\begin{equation*}
 \shat_i^{(3),\mathrm{fin}}(\bar l)
 =-\frac{2\sqrt{a_xa_ya_z}}{\nu_i}
 D_{Y,i}^{\nu_i+1}\bar l^{-\nu_i}.
\end{equation*}
Subtracting the finite strip areas at widths $\bar l$ and $2\bar l$
with weights $1$ and $1/2$ gives eq.~\eqref{eq:GM-coefficient}.
In the full flow, $\bar r_J/\bar r_t\to(3/4)^{-1/(2\alpha_V)}$.
The segment between the turn and the junction therefore lies
entirely in the IR at large widths. The exterior estimates of
Appendix~\ref{AppendixA1} apply to the two outer arms, so the same
expression gives the leading coefficient.

\par\vspace{0.8em}
\noindent{\bfseries $\bullet$ Positivity of the leading coefficient}\par\nobreak
\par\nobreak\vspace{0.5em}

Set $\nu=\nu_i>0$ and $s=(\nu+2)/[2(\nu+1)]$. The ratio of the
two width factors is
\begin{equation*}
 r_\nu=\frac{D_{Y,i}}{D_{\mathrm{RT},i}}
 =1-\frac12 I_{3/4}(s,1/2),
 \qquad I_z(a,b)=\frac{B_z(a,b)}{B(a,b)}.
\end{equation*}
With $t=\sin^2v$,
\begin{equation*}
 I_{3/4}(s,1/2)
 =\frac{\int_0^{\pi/3}\sin^{2s-1}v\,\dd v}
        {\int_0^{\pi/2}\sin^{2s-1}v\,\dd v}
 \geq\frac12.
\end{equation*}
At $s=1$ the ratio is $1/2$. For $1/2<s<1$, the factor
$\sin^{2s-2}v$ decreases with $v$, increasing the fraction of
the integral below $\pi/3$. Hence $r_\nu\leq3/4$. Strict convexity
of $x^{\nu+1}$ gives
\begin{equation}
 2r_\nu^{\nu+1}
 \leq 2\left(\frac{1+1/2}{2}\right)^{\nu+1}
 <1+2^{-\nu-1}.
\end{equation}
The bracket in eq.~\eqref{eq:GM-coefficient} is therefore strictly
positive. This proves $\CGM{i}>0$ for the connected equal-tension
Y network. The relative areas of competing topologies require a
separate comparison.

\subsection{Angular dependence and critical crossover}
\label{AppendixA3}

\par\vspace{0.8em}
\noindent{\bfseries $\bullet$ Rotated area functional}\par\nobreak
\par\nobreak\vspace{0.5em}

In the coordinates of Section~\ref{sec:rotation}, the rotated metric
satisfies
\begin{equation*}
 \begin{aligned}
 g_{\perp\perp}&=g_y\sin^2\theta+g_z\cos^2\theta,\\
 g_{\parallel\parallel}&=g_y\cos^2\theta+g_z\sin^2\theta,\\
 g_{\perp\parallel}&=(g_y-g_z)\sin\theta\cos\theta.
 \end{aligned}
\end{equation*}
Since $g_{\perp\perp}g_{\parallel\parallel}-g_{\perp\parallel}^2
=g_yg_z$, a surface with profile $\bar X_\perp(\bar r)$ extending
along $\bar X_x$ and $\bar X_\parallel$ has induced metric $h$ with
\begin{equation}
 \det h=g_xg_{\bar r\bar r}g_{\parallel\parallel}
       +g_xg_yg_z(\bar X_\perp')^2
       =K_\theta^2+H^2(\bar X_\perp')^2.
\end{equation}
Thus rotation replaces $K_i$ by $K_\theta$ in the first integral
and leaves the junction condition unchanged.

For $\alpha_y=\alpha_z$, the ratio
\begin{equation*}
 f_\theta=\frac{K_\theta}{K_z}
 =\left(\cos^2\theta+\frac{a_z}{a_y}\sin^2\theta\right)^{1/2}
\end{equation*}
is independent of radius in the scaling metric. At fixed turning
radius, both the strip and Y widths acquire a factor $f_\theta$.
At fixed width, the ratio of the turning radii at $\theta$ and at zero
is therefore $f_\theta^{1/\alpha_z}$.
The endpoint momenta scale as $f_\theta^{\nu+1}$, where
$\nu=\nu_z=\nu_y$. For the EWCS, the radial density contributes
$f_\theta$ and the rescaled integration limits contribute
$f_\theta^\nu$. This gives the common factor
$F_\theta=f_\theta^{\nu+1}$ in eq.~\eqref{eq:angular}.

\par\vspace{0.8em}
\noindent{\bfseries $\bullet$ Angular integrals for unequal scaling exponents}\par\nobreak
\par\nobreak\vspace{0.5em}

For the critical curves in Figure~\ref{fig:path}, we evaluate
the areas directly in the IR scaling metric. Define
$J_\theta(\bar r)=\int_0^{\bar r}K_\theta(u)\,\dd u$ and set
$\sin v=(\bar r_t/\bar r)^{\alpha_V}$. The turning point is at
$v=\pi/2$ and the Y junction at $v=\pi/3$. Writing
\begin{equation*}
 B_\theta(v;\bar r_t)=
 \left[
 \frac{\sin^2\theta}{a_y}\bar r_t^{-2\alpha_y}
       \sin^{2\alpha_y/\alpha_V}v
 +\frac{\cos^2\theta}{a_z}\bar r_t^{-2\alpha_z}
       \sin^{2\alpha_z/\alpha_V}v
 \right]^{1/2},
\end{equation*}
we obtain the two width relations
\begin{equation}
 \begin{aligned}
 \bar L(\bar r_t)
 &=\frac{2}{\alpha_V\sqrt{a_r}}
   \int_0^{\pi/2}B_\theta\,\dd v,\\
 \bar l_Y(\bar r_t)
 &=\frac{1}{\alpha_V\sqrt{a_r}}
   \left(\int_0^{\pi/2}+\int_{\pi/3}^{\pi/2}\right)B_\theta\,\dd v.
 \end{aligned}
\end{equation}

On either principal axis these expressions reproduce the factors
$D_{\mathrm{RT},i}$ and $D_{Y,i}$. The same substitution removes
the turning-point singularity from the area integrals. With
$P=H(\bar r_t)$ and $v$ increasing towards the turning point,
the excess area over a straight wall satisfies
\begin{equation*}
 K_\theta\left(\frac{1}{\sqrt{1-P^2/H^2}}-1\right)|\dd\bar r|
 =\frac{P}{\alpha_V\sqrt{a_r}}\,
 \frac{B_\theta}{1+\cos v}\,\dd v.
\end{equation*}
Subtracting two straight walls for the strip and three for the
network gives
\begin{align}
 \shat_{\mathrm{strip}}^{\mathrm{fin}}(\bar L)
 &=\frac{2P}{\alpha_V\sqrt{a_r}}
 \int_0^{\pi/2}\frac{B_\theta}{1+\cos v}\,\dd v
 -2J_\theta(\bar r_t),\\
 \shat^{(3),\mathrm{fin}}(\bar l)
 &=\frac{2P}{\alpha_V\sqrt{a_r}}
 \left(\int_0^{\pi/2}+\int_{\pi/3}^{\pi/2}\right)
 \frac{B_\theta}{1+\cos v}\,\dd v
 \notag\\
 &\quad+J_\theta(\bar r_J)-4J_\theta(\bar r_t).
\end{align}
In each expression, $\bar r_t$ and $P$ refer to the corresponding
surface. We invert the width relations separately for the network
of width $\bar l$ and the strips of widths $\bar l$ and $2\bar l$.
At fixed $\theta$ this gives
\begin{equation*}
 \GMhat(\theta;\bar l)
 =\shat^{(3),\mathrm{fin}}(\bar l)
 -\shat_{\mathrm{strip}}^{\mathrm{fin}}(\bar l)
 -\tfrac12\shat_{\mathrm{strip}}^{\mathrm{fin}}(2\bar l).
\end{equation*}

For two disjoint strips, we compare the two RT configurations using
\begin{equation*}
 \Delta_{\mathrm{RT}}=
 \shat_{\mathrm{strip}}^{\mathrm{fin}}(\bar d)
 +\shat_{\mathrm{strip}}^{\mathrm{fin}}((2\eta+1)\bar d)
 -2\shat_{\mathrm{strip}}^{\mathrm{fin}}(\eta\bar d).
\end{equation*}
For $\Delta_{\mathrm{RT}}<0$, the connected wedge gives
\begin{equation*}
 \widehat E_W(\theta;\eta,\bar d)
 =J_\theta\bigl(\bar r_t(\bar d)\bigr)
 -J_\theta\bigl(\bar r_t((2\eta+1)\bar d)\bigr).
\end{equation*}
For $\Delta_{\mathrm{RT}}\geq0$ we assign zero to the EWCS, following
the convention of Section~\ref{sec:kernels} at exact degeneracy
in the scaling metric.

\par\vspace{0.8em}
\noindent{\bfseries $\bullet$ Crossover near the critical axis}\par\nobreak
\par\nobreak\vspace{0.5em}

At the Weyl--Critical point, $\alpha_x=\alpha_z=1$ and
$0<\alpha_y=\alpha_S<1$. For $0<\theta<\pi/2$,
eq.~\eqref{eq:angular-wall} takes the form
\begin{equation*}
 K_\theta=\cos\theta\sqrt{\frac{a_xa_y}{a_r}}\,
 \bar r^{\alpha_S}
 \sqrt{1+(\bar r/\bar r_\times)^{2(1-\alpha_S)}},
 \qquad
 \bar r_\times=
 \left(\frac{a_y\cos^2\theta}{a_z\sin^2\theta}\right)^{1/[2(1-\alpha_S)]}.
\end{equation*}
For $\nu_z=1+\alpha_S$ and $b_\times=\nu_z/[2(1-\alpha_S)]$,
the radial integral can also be written as
\begin{equation*}
 J_\theta(\bar r)=
 \cos\theta\sqrt{\frac{a_xa_y}{a_r}}\,
 \frac{\bar r^{\nu_z}}{\nu_z}\,
 {}_2F_1\!\left(-\tfrac12,b_\times;1+b_\times;
 -(\bar r/\bar r_\times)^{2(1-\alpha_S)}\right).
\end{equation*}

For fixed $\theta<\pi/2$, the bound
\begin{equation*}
 0\leq B_\theta-\cos\theta\,B_0
 \leq\sin\theta\,B_{\pi/2}
\end{equation*}
bounds the correction to each width by $O(\bar r_t^{-\alpha_S})$.
The leading terms are therefore
\begin{equation*}
 \bar L\sim D_{\mathrm{RT},z}\cos\theta\,\bar r_t^{-1},
 \qquad
 \bar l_Y\sim D_{Y,z}\cos\theta\,\bar r_t^{-1}.
\end{equation*}
Since $H\propto\bar r^{2+\alpha_S}$ and
$K_\theta\sim\cos\theta\,K_z$ as $\bar r\to0$, the three
coefficients acquire the factor $\cos^{2+\alpha_S}\theta$
in eq.~\eqref{eq:WCangular}.

To estimate the crossover width, set $\bar r_t=\bar r_\times$
in the width integrals. The two prefactors inside
$B_\theta$ are then equal, so
\begin{equation*}
 B_\theta(v;\bar r_\times)
 =\frac{\cos\theta}{\sqrt{a_z}\,\bar r_\times}
 \left(\sin^{2\alpha_S/\alpha_V}v+\sin^{2/\alpha_V}v\right)^{1/2}.
\end{equation*}
The remaining integrals are independent of $\theta$. The crossover
widths of the strip and the Y network thus differ by a constant
factor and obey
\begin{equation}
 \bar L_\times\propto\bar l_\times
 \propto \frac{\cos\theta}{\sqrt{a_z}\,\bar r_\times}
 =\frac{\sin\theta}{\sqrt{a_y}\,\bar r_\times^{\alpha_S}}
 \ \propto\ (\cos\theta)^{-\alpha_S/(1-\alpha_S)}
 \quad(\theta\to\pi/2).
\end{equation}
The divergence of these widths explains why the fixed-angle
expansion is nonuniform near the $y$ axis in Figure~\ref{fig:path}.
At $\theta=\pi/2$ the $z$ term vanishes identically and the
powers in eq.~\eqref{eq:WC-y-endpoint} apply.

\section{Numerical backgrounds and entanglement coefficients}
\label{AppendixB}

We construct the zero-temperature backgrounds of Section~\ref{Section4}
at $\rho=1$ by integrating the field equations from the IR to the UV.
We use a logarithmic radial coordinate and factor out the leading
radial dependence of each field. In a noncritical phase, the scalar
associated with a nonzero Hall response decays exponentially in the IR,
while the scalar associated with a vanishing response approaches
$\sqrt{30}$. On the Weyl--Trivial branch we evolve $\phi_1$ linearly
where its backreaction is negligible and match it to the nonlinear
solution at larger radii. At criticality we start from the anisotropic
scaling solutions perturbed by irrelevant deformations.

We adjust the free IR parameters until the sources in the physical
UV coordinates reproduce the ratios in eq.~\eqref{eq:tuning-parameters}.
We then obtain the Hall responses from eq.~\eqref{eq:hall} and the
leading entanglement coefficients from eq.~\eqref{eq:common-ir-factor}.
We check the results by varying the radial cutoffs, the integration
precision and, where applicable, the matching radius for $\phi_1$,
keeping the physical source ratios fixed.

We use the normalization in eq.~\eqref{eq:density} and set $\eta=2$.
For the width scans in Figures~\ref{fig:width-scan-mass-comparison},
\ref{fig:weighted} and~\ref{fig:parts}, we take $\bar L=2\bar d=\bar l$.
The substitution $\bar r=\bar r_t e^{t^2}$ removes the square-root
singularity at each turning point. We invert the width relation
separately for each RT surface and Y network, imposing
$H(\bar r_t)/H(\bar r_J)=\sqrt{3}/2$ at the junction.
For the part of a surface below the numerical grid, we use the
matched IR expansion.

After the straight-wall subtraction of Appendix~\ref{AppendixA},
the area difference between the connected and disconnected RT
configurations is
\begin{equation}
 \Delta_{\mathrm{RT}}=
 \shat_{\mathrm{strip},i}^{\mathrm{fin}}(\bar L/2)
 +\shat_{\mathrm{strip},i}^{\mathrm{fin}}(5\bar L/2)
 -2\shat_{\mathrm{strip},i}^{\mathrm{fin}}(\bar L).
\end{equation}
We find $\Delta_{\mathrm{RT}}<0$ along all three axes at every
sampled width for the three critical backgrounds in
Figure~\ref{fig:weighted} and for A--D in
Figure~\ref{fig:equalhall-sequences}. Evaluating the entropy
differences independently by integrating the Hamilton--Jacobi
relation by parts, $\Delta\shat_{\mathrm{strip},i}
=[P\bar L]-\int\bar L\,\dd P$ with $P=H(\bar r_t)$, gives the
same $\Delta_{\mathrm{RT}}$ to within $7\times10^{-7}$ in relative terms.

\subsection{Entanglement coefficients and critical scaling}
\label{AppendixB1}

Along Paths~I and~II in Figure~\ref{fig:model-phase}, we fix
$\mu_{\mathrm W}=0.1$ and $0.3$, respectively, and vary
$\mu_{Z_2}$ from $0.1$ to $2$. We match the two Weyl--Critical
solutions separately and obtain
$\mu_{Z_2,c}^{\mathrm I}\simeq0.7451$ and
$\mu_{Z_2,c}^{\mathrm{II}}\simeq0.7523$.
On each path we sample ten noncritical backgrounds on each side
of the transition. The closest points lie $0.02$ from the respective
critical value.

To isolate the effect of varying $\mu_{\mathrm W}$, we compare
the two paths at the same $\mu_{Z_2}$. In addition to the shared
endpoints, we match two further backgrounds on Path~II to values
of $\mu_{Z_2}$ on Path~I. This gives two comparisons in each phase
without interpolation. For each observable $F$ we define
\begin{equation}
 D_F(\mu_{Z_2})=F(0.3,\mu_{Z_2})-F(0.1,\mu_{Z_2}),
 \qquad
 F\in\{\CE{y},\CE{z},\tilde\sigma_A,\tilde\sigma_Z\}.
\end{equation}
We write $D_y=D_{\CE{y}}$ and $D_z=D_{\CE{z}}$.
If $F=f(\mu_{\mathrm W})+g(\mu_{Z_2})$, the mixed difference
$\Delta D_F=D_F(v)-D_F(u)$ vanishes for any two values $u<v$
of $\mu_{Z_2}$ within a phase.

\begin{table}[!htbp]
\centering\small
\begin{tabular}{lrrrrr}
\toprule
Phase & $\mu_{Z_2}$ & $10^3D_y$ & $10^3D_z$ &
$10^3D_{\tilde\sigma_A}$ & $10^3D_{\tilde\sigma_Z}$\\
\midrule
Weyl--$Z_2$ & 0.1    & $+13.05$  & $-24.64$ & $-55.94$ & $+0.1199$\\
            & 0.6048 & $+11.35$  & $-32.74$ & $-50.77$ & $+8.118$\\
\addlinespace
Weyl--Trivial & 1.2765 & $+0.1018$ & $-2.014$ & $-37.64$ & $0$\\
              & 2      & $+0.3127$ & $-1.280$ & $-28.19$ & $0$\\
\bottomrule
\end{tabular}
\caption{Changes in the leading EWCS coefficients and normalized
Hall responses as $\mu_{\mathrm W}$ increases from $0.1$ to $0.3$
at fixed $\mu_{Z_2}$. All differences are multiplied by $10^3$.}
\label{tab:common-mass-full}
\end{table}

Table~\ref{tab:common-mass-full} gives $D_y>0$ and $D_z<0$ at
all four values of $\mu_{Z_2}$. Both $\Delta D_y$ and $\Delta D_z$
are negative on the sampled Weyl--$Z_2$ rectangle and positive on
the Weyl--Trivial rectangle. The mixed difference
$\Delta D_{\tilde\sigma_A}$ is positive on both rectangles.
By eq.~\eqref{eq:coefficient-ratio}, the mixed differences of $c_i$
and $\CGM{i}$ have the same signs as those of $\CE{i}$.
Thus the two sources affect the entanglement coefficients and the
Weyl Hall response nonadditively even where $\tilde\sigma_Z=0$.

To trace the changes in Figure~\ref{fig:entanglement-readouts}
to the IR metric, we use eq.~\eqref{eq:metric-response-decomposition}.
In Table~\ref{tab:geometry-contributions}, $\delta\ln Q_i$ is the
logarithm of the ratio of the final to the initial coefficient.
Within each noncritical phase, $a_r$ is fixed, so
$\delta\ln Q_i=\delta\ln q_i$ for all three quantities.
The normal and transverse metric coefficients contribute
$-\delta\ln a_i$ and $\tfrac12\delta\ln a_j$ ($j\ne i$), respectively.

\begin{table}[!htbp]
\centering\small
\setlength{\tabcolsep}{4pt}
\begin{tabular}{cccrrrr}
\toprule
$\mu_{\mathrm W}$ & $\mu_{Z_2}$ & $i$ &
$a_x$ term & $a_y$ term & $a_z$ term & $\delta\ln Q_i$\\
\midrule
$0.1$ & $0.1\to0.7251$ & $y$
 & $-1.36\times10^{-6}$ & $-1.597$ & $-6.41\times10^{-4}$ & $-1.598$\\
 & & $z$
 & $-1.36\times10^{-6}$ & $+0.7986$ & $+1.28\times10^{-3}$ & $+0.7999$\\
\addlinespace
$0.1$ & $0.7651\to2$ & $y$
 & $+2.02\times10^{-4}$ & $+3.755$ & $-1.10\times10^{-3}$ & $+3.754$\\
 & & $z$
 & $+2.02\times10^{-4}$ & $-1.877$ & $+2.19\times10^{-3}$ & $-1.875$\\
\midrule
$0.1\to0.3$ & $0.1$ & $y$
 & $-1.64\times10^{-7}$ & $+1.73\times10^{-4}$ & $+3.59\times10^{-2}$ & $+3.604\times10^{-2}$\\
 & & $z$
 & $-1.64\times10^{-7}$ & $-8.66\times10^{-5}$ & $-7.17\times10^{-2}$ & $-7.182\times10^{-2}$\\
\addlinespace
$0.1\to0.3$ & $2$ & $y$
 & $-5.19\times10^{-7}$ & $-3.90\times10^{-3}$ & $+1.68\times10^{-2}$ & $+1.289\times10^{-2}$\\
 & & $z$
 & $-5.19\times10^{-7}$ & $+1.95\times10^{-3}$ & $-3.36\times10^{-2}$ & $-3.163\times10^{-2}$\\
\bottomrule
\end{tabular}
\caption{Contributions of the IR metric coefficients to
$\delta\ln Q_i$ along Path~I (upper block) and between Paths~I
and~II (lower block). Arrows indicate the source ratio varied in
each comparison. The last column uses the unrounded contributions.}
\label{tab:geometry-contributions}
\end{table}

Along Path~I, the $a_y$ term dominates and changes sign between
the two phases, as shown in the upper block of
Table~\ref{tab:geometry-contributions}. In the lower block,
varying $\mu_{\mathrm W}$ at fixed $\mu_{Z_2}$ mainly changes $a_z$.
In each comparison the dominant term enters the changes in $Q_y$
and $Q_z$ with opposite signs.

The two Weyl--Critical solutions share the exponent
$\alpha_S\simeq0.4073$ but have different leading coefficients,
as shown in Table~\ref{tab:critical-strip-coefficients}.
The symmetric Double-Critical solution at
$\mu_{\mathrm W}=\mu_{Z_2}\simeq0.9088$ has $\alpha_D\simeq0.4096$
and IR metric coefficients
\begin{equation*}
 (a_r,a_x,a_y,a_z)\simeq(2.36652,2.36652,0.28306,0.28306).
\end{equation*}
We obtain $\nu_i$ from eqs.~\eqref{eq:WCexponents}
and~\eqref{eq:DCpowers} for the two types of critical point.

\begin{table}[!htbp]
\centering\small
\begin{tabular}{llrrrr}
\toprule
Background & $i$ & $\nu_i$ & $C_{c,i}$ & $\CE{i}$ & $\CGM{i}$\\
\midrule
Weyl--Critical, Path~I  & $x$ & 1.4073 & 0.1695 & 0.2089 & 0.07761\\
                        & $y$ & 4.9103 & 13.04  & 11.12  & 4.275\\
                        & $z$ & 1.4073 & 0.1681 & 0.2072 & 0.07699\\
\addlinespace
Weyl--Critical, Path~II & $x$ & 1.4073 & 0.1743 & 0.2148 & 0.07983\\
                        & $y$ & 4.9103 & 13.48  & 11.49  & 4.417\\
                        & $z$ & 1.4073 & 0.1613 & 0.1987 & 0.07385\\
\addlinespace
Double-Critical & $x$   & 0.8191 & 0.0722 & 0.1001 & 0.0335\\
                & $y,z$ & 3.4416 & 3.2497 & 3.0533 & 1.2517\\
\bottomrule
\end{tabular}
\caption{Leading coefficients at criticality for strips normal to
$i$. The last three columns multiply $\bar L^{2-\nu_i}$,
$\bar d^{-\nu_i}$ and $\bar l^{-\nu_i}$, respectively.}
\label{tab:critical-strip-coefficients}
\end{table}

\FloatBarrier

For Figure~\ref{fig:weighted} we evaluate eq.~\eqref{eq:weighted-test}
at 83 widths from $\bar L=0.1$ to $10^3$ for each background.
Table~\ref{TableB4} compares the products at $\bar L=40$, where all
turning points lie inside the grid, with their IR limits.

\begin{table}[!htbp]
\centering\small
\begin{tabular}{lrrrr}
\toprule
Background & $\mathcal V_c$ & $\mathcal V_E$ &
$\mathcal V_{\mathrm{GM}}$ & $27/\kappa_V^3$\\
\midrule
Weyl--Critical, Path~I  & 1.0927 & 1.0966 & 1.0924 & 1.08826\\
Weyl--Critical, Path~II & 1.0927 & 1.0964 & 1.0923 & 1.08826\\
Double-Critical         & 1.2490 & 1.2497 & 1.2493 & 1.23199\\
\bottomrule
\end{tabular}
\caption{Weighted products at $\bar L=40$ and their IR limits
from the metric.}
\label{TableB4}
\end{table}

The largest relative deviation among the nine products falls
from $1.44\%$ at $\bar L=40$ to at most $0.09\%$ at $\bar L=10^3$.
At the latter width we use the matched IR expansion along $y$ for
the Weyl--Critical solutions and along $y$ and $z$ for the
Double-Critical solution. Varying the integration and IR matching
procedures at selected widths changes the products by less than
$2\times10^{-6}$.

For the angular profiles in Figure~\ref{fig:path}, we work directly
in the IR scaling geometries on Path~I at
$\mu_{Z_2}-\mu_{Z_2,c}^{\mathrm I}=0,\pm0.1,\pm0.2$ and fix
$\bar d=\bar l=10^5$. The noncritical profiles follow from
eq.~\eqref{eq:angular}. At criticality we evaluate the integrals in
Appendix~\ref{AppendixA3} over the full angular range, including
$\theta=\pi/2$. The width at which the full geometry reproduces
the IR profile can depend on the angle.

\FloatBarrier

\subsection{Entanglement at fixed anomalous Hall responses}
\label{AppendixB2}

We now vary both source ratios while keeping the two Hall responses
fixed. On the Weyl--Trivial branch, $A_z(0)=a_0$ and
$C_y(r)\sim c_0 r^{-1+\sqrt{259/19}}$ in the integration coordinates,
so $\tilde\sigma_Z=0$. In the radial gauge used for shooting,
we fix the coefficient of the leading irrelevant mode of $\phi_2$
to $-10$ and choose five values of $c_0$ for each sequence in
Figure~\ref{fig:equalhall-sequences}. At each value we adjust
$a_0$ and the amplitude of the decaying mode of $\phi_1$ to
impose $\rho=1$ and $\tilde\sigma_A=\sigma_0$.

Across the ten solutions, $|\rho-1|$ and $|\tilde\sigma_A-\sigma_0|$
at the matching cutoff reach maxima of $3.39\times10^{-10}$ and
$1.50\times10^{-10}$, respectively. Rematching A--D with different
radial cutoffs, integration precision and scalar matching procedures
changes the leading coefficients by less than $3\times10^{-7}$
in relative terms.

\begin{table}[!htbp]
\centering\small
\setlength{\tabcolsep}{5pt}
\begin{tabular}{ccrrrrrr}
\toprule
 & $(\tilde\sigma_A,\tilde\sigma_Z)$ &
$\mu_{\mathrm W}$ & $\mu_{Z_2}$ & $q_x$ & $q_y$ & $q_z$ & $Q_y/Q_z$\\
\midrule
A & $(0.985,0)$ & 0.179575 & 1.273423 & 1.60680 & 0.39768 & 1.56497 & 0.25411\\
B & $(0.985,0)$ & 0.206549 & 1.993284 & 1.21036 & 0.70082 & 1.17890 & 0.59447\\
\addlinespace
C & $(0.975,0)$ & 0.231493 & 1.276056 & 1.61636 & 0.40012 & 1.54623 & 0.25877\\
D & $(0.975,0)$ & 0.266537 & 1.997290 & 1.21756 & 0.70509 & 1.16483 & 0.60532\\
\bottomrule
\end{tabular}
\caption{Endpoints of the two sequences in
Figure~\ref{fig:equalhall-sequences}. The normalized coefficients
$q_i$ are defined in eq.~\eqref{eq:normalized-directional-strength}.
All four backgrounds have $\mathcal Q/k_Q=(4/19)^{3/2}$.}
\label{TableB5}
\end{table}

From A to B and from C to D in Table~\ref{TableB5}, $Q_y/Q_z=q_y/q_z$
increases by a factor of about $2.34$, while the relative change
in $Q_z/Q_x$ is below $0.01\%$ in each pair. In the Trivial--Trivial
phase, the two examples with $(\mu_{\mathrm W},\mu_{Z_2})$ equal to
$(1.716,1.716)$ and $(1.716,1.616)$ give $Q_y/Q_z=1$ and
$0.07435$, respectively, with both Hall responses equal to zero.

To compare the three entanglement quantities at finite widths,
we evaluate them for A--D along each principal axis at
$\bar L=10^{n/8}$ with $n=-8,\ldots,56$. All turning points
lie inside the numerical grid. For $\eta=2$ and $\nu_i=2$,
eqs.~\eqref{eq:partitionratios} and~\eqref{eq:finite-partitions}
give the common limits in Figure~\ref{fig:parts},
\begin{equation*}
 \lim_{\bar L\to\infty}
 \bigl(R_{E,i},R_{\mathrm{GM},i},\GMhat_i/\ehat{i}\bigr)
 \simeq (1.11321,\,0.44117,\,0.09908).
\end{equation*}
The third ratio equals $R_{\mathrm{GM},i}/(4R_{E,i})$ because
$\bar l=2\bar d$. At $\bar L\simeq4.22$, for example, $R_{E,y}$
is $1.981$ in A and $1.575$ in B. At $\bar L=10^7$ the relative
deviations of all three ratios from their respective limits are
at most $0.045\%$ on all axes of A--D.

At this same width, direct integration for the two orientations
shown in Figure~\ref{fig:parts} gives
\begin{equation*}
 \left(\frac{\widehat c_y}{\widehat c_z},
       \frac{\ehat{y}}{\ehat{z}}\right)
 \simeq
 \begin{cases}
 (0.25405,\,0.25403) & \text{in A},\\
 (0.59443,\,0.59441) & \text{in B}.
 \end{cases}
\end{equation*}
Both estimates agree with the corresponding IR ratio in
Table~\ref{TableB5} to within $0.04\%$. The ratios between
orientations therefore remain distinct in A and B even as the
ratios between partitions approach common limits.

\FloatBarrier
\endgroup

%% file: main.bbl
\providecommand{\href}[2]{#2}\begingroup\raggedright\begin{thebibliography}{10}

\bibitem{Maldacena1999}
J.~Maldacena, \emph{The large-n limit of superconformal field theories and supergravity}, \href{https://doi.org/10.1023/a:1026654312961}{\emph{International Journal of Theoretical Physics} {\bfseries 38} (1999) 1113–1133}.

\bibitem{Gubser1998}
S.~Gubser, I.~Klebanov and A.~Polyakov, \emph{Gauge theory correlators from non-critical string theory}, \href{https://doi.org/10.1016/s0370-2693(98)00377-3}{\emph{Physics Letters B} {\bfseries 428} (1998) 105–114}.

\bibitem{Witten1998}
E.~Witten, \emph{Anti de sitter space and holography}, \href{https://doi.org/10.4310/atmp.1998.v2.n2.a2}{\emph{Advances in Theoretical and Mathematical Physics} {\bfseries 2} (1998) 253–291}.

\bibitem{HuhPark2026}
J.~Huh and C.~Park, \emph{{Dual gravities from entanglement entropy}}, \href{https://doi.org/10.1103/mb5z-xt7n}{\emph{Phys. Rev. D} {\bfseries 114} (2026) 086020} [\href{https://arxiv.org/abs/2603.25270}{{\ttfamily 2603.25270}}].

\bibitem{RT2006}
S.~Ryu and T.~Takayanagi, \emph{{Holographic derivation of entanglement entropy from AdS/CFT}}, \href{https://doi.org/10.1103/PhysRevLett.96.181602}{\emph{Phys. Rev. Lett.} {\bfseries 96} (2006) 181602} [\href{https://arxiv.org/abs/hep-th/0603001}{{\ttfamily hep-th/0603001}}].

\bibitem{RyuTakayanagi2006Aspects}
S.~Ryu and T.~Takayanagi, \emph{{Aspects of Holographic Entanglement Entropy}}, \href{https://doi.org/10.1088/1126-6708/2006/08/045}{\emph{JHEP} {\bfseries 08} (2006) 045} [\href{https://arxiv.org/abs/hep-th/0605073}{{\ttfamily hep-th/0605073}}].

\bibitem{Ju2023}
X.-X.~Ju, T.-Z.~Lai, Y.-W.~Sun and Y.-T.~Wang, \emph{Holographic n-partite information in hyperscaling violating geometry}, \href{https://doi.org/10.1007/jhep08(2023)064}{\emph{Journal of High Energy Physics} {\bfseries 2023} (2023) }.

\bibitem{Ju2024UpperBound}
X.-X.~Ju, W.-B.~Pan, Y.-W.~Sun and Y.~Zhao, \emph{Holographic multipartite entanglement from the upper bound of $n$-partite information},  2024.
\newblock 10.48550/ARXIV.2411.07790.

\bibitem{Ju2025}
X.-X.~Ju, W.-B.~Pan, Y.-W.~Sun, Y.-T.~Wang and Y.~Zhao, \emph{More on the upper bound of holographic n-partite information}, \href{https://doi.org/10.1007/jhep03(2025)184}{\emph{Journal of High Energy Physics} {\bfseries 2025} (2025) }.

\bibitem{BasakMalvimatYoon2026}
J.K.~Basak, V.~Malvimat and J.~Yoon, \emph{{A new genuine multipartite entanglement measure: from qubits to multiboundary wormholes}}, \href{https://doi.org/10.1093/ptep/ptag131}{\emph{PTEP} {\bfseries 2026} (2026) 093A02} [\href{https://arxiv.org/abs/2411.11961}{{\ttfamily 2411.11961}}].

\bibitem{Ahn2025LatentEntropy}
B.~Ahn, J.K.~Basak, K.-Y.~Kim, G.B.~Koo, V.~Malvimat and J.~Yoon, \emph{Probing the hierarchy of genuine multipartite entanglement with generalized latent entropy},  2025.
\newblock 10.48550/ARXIV.2510.19922.

\bibitem{Takayanagi2018}
T.~Takayanagi and K.~Umemoto, \emph{{Entanglement of purification through holographic duality}}, \href{https://doi.org/10.1038/s41567-018-0075-2}{\emph{Nature Phys.} {\bfseries 14} (2018) 573} [\href{https://arxiv.org/abs/1708.09393}{{\ttfamily 1708.09393}}].

\bibitem{Nguyen2018}
P.~Nguyen, T.~Devakul, M.G.~Halbasch, M.P.~Zaletel and B.~Swingle, \emph{{Entanglement of purification: from spin chains to holography}}, \href{https://doi.org/10.1007/JHEP01(2018)098}{\emph{JHEP} {\bfseries 01} (2018) 098} [\href{https://arxiv.org/abs/1709.07424}{{\ttfamily 1709.07424}}].

\bibitem{Dutta2021}
S.~Dutta and T.~Faulkner, \emph{{A canonical purification for the entanglement wedge cross-section}}, \href{https://doi.org/10.1007/JHEP03(2021)178}{\emph{JHEP} {\bfseries 03} (2021) 178} [\href{https://arxiv.org/abs/1905.00577}{{\ttfamily 1905.00577}}].

\bibitem{Gadde2022}
A.~Gadde, V.~Krishna and T.~Sharma, \emph{{New multipartite entanglement measure and its holographic dual}}, \href{https://doi.org/10.1103/PhysRevD.106.126001}{\emph{Phys. Rev. D} {\bfseries 106} (2022) 126001} [\href{https://arxiv.org/abs/2206.09723}{{\ttfamily 2206.09723}}].

\bibitem{Iizuka2025}
N.~Iizuka and M.~Nishida, \emph{{Genuine multientropy and holography}}, \href{https://doi.org/10.1103/714c-byxq}{\emph{Phys. Rev. D} {\bfseries 112} (2025) 026011} [\href{https://arxiv.org/abs/2502.07995}{{\ttfamily 2502.07995}}].

\bibitem{BasuWenXu2026}
D.~Basu, Q.~Wen and M.~Xu, \emph{{Multipartite entanglement geometry in AdS/BCFT}},  \href{https://arxiv.org/abs/2610.11921}{{\ttfamily 2610.11921}}.

\bibitem{Balasubramanian2026GHZ}
V.~Balasubramanian, M.J.~Kang, C.~Cummings, C.~Murdia and S.F.~Ross, \emph{{Purely Greenberger--Horne--Zeilinger-like entanglement is forbidden in holography}}, \href{https://doi.org/10.1103/g5rw-nvnr}{\emph{Phys. Rev. Lett.} {\bfseries 136} (2026) 031602} [\href{https://arxiv.org/abs/2509.03621}{{\ttfamily 2509.03621}}].

\bibitem{Jiang2025GHZ}
L.~Jiang and Y.~Liu, \emph{The holographic dual of the {GHZ} state},  \href{https://arxiv.org/abs/2508.17898}{{\ttfamily 2508.17898}}.

\bibitem{Ju2026}
X.-X.~Ju, B.-H.~Liu, Y.-W.~Sun, B.-Y.~Xu and Y.~Zhao, \emph{Holographic multipartite entanglement structures in ir modified geometries}, \href{https://doi.org/10.1007/jhep03(2026)095}{\emph{Journal of High Energy Physics} {\bfseries 2026} (2026) }.

\bibitem{MyersSingh2012}
R.C.~Myers and A.~Singh, \emph{{Comments on Holographic Entanglement Entropy and RG Flows}}, \href{https://doi.org/10.1007/JHEP04(2012)122}{\emph{JHEP} {\bfseries 04} (2012) 122} [\href{https://arxiv.org/abs/1202.2068}{{\ttfamily 1202.2068}}].

\bibitem{LiuMezei2014}
H.~Liu and M.~Mezei, \emph{{Probing renormalization group flows using entanglement entropy}}, \href{https://doi.org/10.1007/JHEP01(2014)098}{\emph{JHEP} {\bfseries 01} (2014) 098} [\href{https://arxiv.org/abs/1309.6935}{{\ttfamily 1309.6935}}].

\bibitem{Nishioka2018}
T.~Nishioka, \emph{{Entanglement entropy: holography and renormalization group}}, \href{https://doi.org/10.1103/RevModPhys.90.035007}{\emph{Rev. Mod. Phys.} {\bfseries 90} (2018) 035007} [\href{https://arxiv.org/abs/1801.10352}{{\ttfamily 1801.10352}}].

\bibitem{Ji2025Geometry}
X.~Ji, X.-X.~Ju, Y.-W.~Sun, Y.-T.~Wang and H.-L.~Zhou, \emph{{Holographic geometry/real-space entanglement correspondence and metric reconstruction}}, \href{https://doi.org/10.1007/JHEP09(2025)081}{\emph{JHEP} {\bfseries 09} (2025) 081} [\href{https://arxiv.org/abs/2505.08534}{{\ttfamily 2505.08534}}].

\bibitem{Ju2024}
X.-X.~Ju, T.-Z.~Lai, B.-H.~Liu, W.-B.~Pan and Y.-W.~Sun, \emph{Entanglement structures from modified ir geometry}, \href{https://doi.org/10.1007/jhep07(2024)181}{\emph{Journal of High Energy Physics} {\bfseries 2024} (2024) }.

\bibitem{Chen:2026rew}
X.~Chen, X.~Ji, X.-X.~Ju, W.-P.~Li and Y.-W.~Sun, \emph{{Long-range multipartite entanglement in holographic gapless systems}}, \href{https://doi.org/10.1007/JHEP12(2026)044}{\emph{JHEP} {\bfseries 12} (2026) 044} [\href{https://arxiv.org/abs/2608.09056}{{\ttfamily 2608.09056}}].

\bibitem{Chen2026Nodal}
X.~Chen, X.~Ji and Y.-W.~Sun, \emph{{Multipartite entanglement characterizing topological phase transitions in holographic nodal line semimetals}}, \href{https://doi.org/10.1007/JHEP07(2026)072}{\emph{JHEP} {\bfseries 07} (2026) 072} [\href{https://arxiv.org/abs/2602.01545}{{\ttfamily 2602.01545}}].

\bibitem{Chen2026}
X.~Chen, X.~Ji, W.-P.~Li and Y.-W.~Sun, \emph{{Detecting Topological Transitions and Anisotropy through Multipartite Entanglement in Holographic Weyl Semimetals}},  \href{https://arxiv.org/abs/2606.05757}{{\ttfamily 2606.05757}}.

\bibitem{LiuNiuWu2019}
P.~Liu, C.~Niu and J.-P.~Wu, \emph{{The Effect of Anisotropy on Holographic Entanglement Entropy and Mutual Information}}, \href{https://doi.org/10.1016/j.physletb.2019.07.035}{\emph{Phys. Lett. B} {\bfseries 796} (2019) 155} [\href{https://arxiv.org/abs/1905.06808}{{\ttfamily 1905.06808}}].

\bibitem{ChuGiataganas2020}
C.-S.~Chu and D.~Giataganas, \emph{{$c$-Theorem for Anisotropic RG Flows from Holographic Entanglement Entropy}}, \href{https://doi.org/10.1103/PhysRevD.101.046007}{\emph{Phys. Rev. D} {\bfseries 101} (2020) 046007} [\href{https://arxiv.org/abs/1906.09620}{{\ttfamily 1906.09620}}].

\bibitem{Wan2011}
X.~Wan, A.~Turner, A.~Vishwanath and S.Y.~Savrasov, \emph{{Topological semimetal and Fermi-arc surface states in the electronic structure of pyrochlore iridates}}, \href{https://doi.org/10.1103/PhysRevB.83.205101}{\emph{Phys. Rev. B} {\bfseries 83} (2011) 205101} [\href{https://arxiv.org/abs/1007.0016}{{\ttfamily 1007.0016}}].

\bibitem{Zyuzin2012}
A.A.~Zyuzin and A.A.~Burkov, \emph{{Topological response in Weyl semimetals and the chiral anomaly}}, \href{https://doi.org/10.1103/PhysRevB.86.115133}{\emph{Phys. Rev. B} {\bfseries 86} (2012) 115133} [\href{https://arxiv.org/abs/1206.1868}{{\ttfamily 1206.1868}}].

\bibitem{Burkov2014}
A.A.~Burkov, \emph{{Anomalous Hall Effect in Weyl Metals}}, \href{https://doi.org/10.1103/PhysRevLett.113.187202}{\emph{Phys. Rev. Lett.} {\bfseries 113} (2014) 187202} [\href{https://arxiv.org/abs/1406.3033}{{\ttfamily 1406.3033}}].

\bibitem{Nagaosa2010}
N.~Nagaosa, J.~Sinova, S.~Onoda, A.H.~MacDonald and N.P.~Ong, \emph{{Anomalous Hall effect}}, \href{https://doi.org/10.1103/RevModPhys.82.1539}{\emph{Rev. Mod. Phys.} {\bfseries 82} (2010) 1539} [\href{https://arxiv.org/abs/0904.4154}{{\ttfamily 0904.4154}}].

\bibitem{Armitage2018}
N.P.~Armitage, E.J.~Mele and A.~Vishwanath, \emph{{Weyl and Dirac Semimetals in Three Dimensional Solids}}, \href{https://doi.org/10.1103/RevModPhys.90.015001}{\emph{Rev. Mod. Phys.} {\bfseries 90} (2018) 015001} [\href{https://arxiv.org/abs/1705.01111}{{\ttfamily 1705.01111}}].

\bibitem{LandsteinerLiu2016}
K.~Landsteiner and Y.~Liu, \emph{{The holographic Weyl semi-metal}}, \href{https://doi.org/10.1016/j.physletb.2015.12.052}{\emph{Phys. Lett. B} {\bfseries 753} (2016) 453} [\href{https://arxiv.org/abs/1505.04772}{{\ttfamily 1505.04772}}].

\bibitem{Landsteiner2016}
K.~Landsteiner, Y.~Liu and Y.-W.~Sun, \emph{{Quantum phase transition between a topological and a trivial semimetal from holography}}, \href{https://doi.org/10.1103/PhysRevLett.116.081602}{\emph{Phys. Rev. Lett.} {\bfseries 116} (2016) 081602} [\href{https://arxiv.org/abs/1511.05505}{{\ttfamily 1511.05505}}].

\bibitem{Landsteiner2020Review}
K.~Landsteiner, Y.~Liu and Y.-W.~Sun, \emph{{Holographic topological semimetals}}, \href{https://doi.org/10.1007/s11433-019-1477-7}{\emph{Sci. China Phys. Mech. Astron.} {\bfseries 63} (2020) 250001} [\href{https://arxiv.org/abs/1911.07978}{{\ttfamily 1911.07978}}].

\bibitem{Baggioli2021c}
M.~Baggioli and D.~Giataganas, \emph{{Detecting Topological Quantum Phase Transitions via the c-Function}}, \href{https://doi.org/10.1103/PhysRevD.103.026009}{\emph{Phys. Rev. D} {\bfseries 103} (2021) 026009} [\href{https://arxiv.org/abs/2007.07273}{{\ttfamily 2007.07273}}].

\bibitem{Baggioli2023}
M.~Baggioli, Y.~Liu and X.-M.~Wu, \emph{{Entanglement entropy as an order parameter for strongly coupled nodal line semimetals}}, \href{https://doi.org/10.1007/JHEP05(2023)221}{\emph{JHEP} {\bfseries 05} (2023) 221} [\href{https://arxiv.org/abs/2302.11096}{{\ttfamily 2302.11096}}].

\bibitem{Ji2021}
X.~Ji, Y.~Liu, Y.-W.~Sun and Y.-L.~Zhang, \emph{{A Weyl-Z$_{2}$ semimetal from holography}}, \href{https://doi.org/10.1007/JHEP12(2021)066}{\emph{JHEP} {\bfseries 12} (2021) 066} [\href{https://arxiv.org/abs/2109.05993}{{\ttfamily 2109.05993}}].

\bibitem{Chen2025Invariant}
X.~Chen, X.~Ji and Y.-W.~Sun, \emph{{Topological invariant for holographic Weyl-Z$_{2}$ semimetal}}, \href{https://doi.org/10.1007/JHEP08(2025)048}{\emph{JHEP} {\bfseries 08} (2025) 048} [\href{https://arxiv.org/abs/2503.12791}{{\ttfamily 2503.12791}}].

\bibitem{Landsteiner2016Notes}
K.~Landsteiner, \emph{{Notes on Anomaly Induced Transport}}, \href{https://doi.org/10.5506/APhysPolB.47.2617}{\emph{Acta Phys. Polon. B} {\bfseries 47} (2016) 2617} [\href{https://arxiv.org/abs/1610.04413}{{\ttfamily 1610.04413}}].

\bibitem{BurkovKim2016}
A.A.~Burkov and Y.B.~Kim, \emph{{$Z_2$ and Chiral Anomalies in Topological Dirac Semimetals}}, \href{https://doi.org/10.1103/PhysRevLett.117.136602}{\emph{Phys. Rev. Lett.} {\bfseries 117} (2016) 136602} [\href{https://arxiv.org/abs/1606.08446}{{\ttfamily 1606.08446}}].

\bibitem{Nishioka2009}
T.~Nishioka, S.~Ryu and T.~Takayanagi, \emph{{Holographic Entanglement Entropy: An Overview}}, \href{https://doi.org/10.1088/1751-8113/42/50/504008}{\emph{J. Phys. A} {\bfseries 42} (2009) 504008} [\href{https://arxiv.org/abs/0905.0932}{{\ttfamily 0905.0932}}].

\bibitem{Terhal2002}
B.M.~Terhal, M.~Horodecki, D.W.~Leung and D.P.~DiVincenzo, \emph{{The entanglement of purification}}, \href{https://doi.org/10.1063/1.1498001}{\emph{J. Math. Phys.} {\bfseries 43} (2002) 4286} [\href{https://arxiv.org/abs/quant-ph/0202044}{{\ttfamily quant-ph/0202044}}].

\bibitem{Akers2020}
C.~Akers and P.~Rath, \emph{{Entanglement Wedge Cross Sections Require Tripartite Entanglement}}, \href{https://doi.org/10.1007/JHEP04(2020)208}{\emph{JHEP} {\bfseries 04} (2020) 208} [\href{https://arxiv.org/abs/1911.07852}{{\ttfamily 1911.07852}}].

\bibitem{Hayden2021}
P.~Hayden, O.~Parrikar and J.~Sorce, \emph{{The Markov gap for geometric reflected entropy}}, \href{https://doi.org/10.1007/JHEP10(2021)047}{\emph{JHEP} {\bfseries 10} (2021) 047} [\href{https://arxiv.org/abs/2107.00009}{{\ttfamily 2107.00009}}].

\bibitem{Headrick2010}
M.~Headrick, \emph{{Entanglement Renyi entropies in holographic theories}}, \href{https://doi.org/10.1103/PhysRevD.82.126010}{\emph{Phys. Rev. D} {\bfseries 82} (2010) 126010} [\href{https://arxiv.org/abs/1006.0047}{{\ttfamily 1006.0047}}].

\bibitem{Gadde2023}
A.~Gadde, V.~Krishna and T.~Sharma, \emph{{Towards a classification of holographic multi-partite entanglement measures}}, \href{https://doi.org/10.1007/JHEP08(2023)202}{\emph{JHEP} {\bfseries 08} (2023) 202} [\href{https://arxiv.org/abs/2304.06082}{{\ttfamily 2304.06082}}].

\bibitem{Hu2026}
M.~Hu, S.~Lin and I.~Nechita, \emph{Multi-entropy in random tensor networks}, \href{https://doi.org/10.1007/jhep08(2026)136}{\emph{Journal of High Energy Physics} {\bfseries 2026} (2026) }.

\bibitem{Iizuka2025More}
N.~Iizuka, S.~Lin and M.~Nishida, \emph{{More on genuine multientropy and holography}}, \href{https://doi.org/10.1103/x76v-mr6n}{\emph{Phys. Rev. D} {\bfseries 112} (2025) 066014} [\href{https://arxiv.org/abs/2504.16589}{{\ttfamily 2504.16589}}].

\bibitem{YuanLiZhou2026}
M.-K.~Yuan, M.~Li and Y.~Zhou, \emph{{Multi-entropy from linking in Chern--Simons theory}}, \href{https://doi.org/10.1007/JHEP09(2026)010}{\emph{JHEP} {\bfseries 09} (2026) 010} [\href{https://arxiv.org/abs/2510.18408}{{\ttfamily 2510.18408}}].

\bibitem{Ma2026Junction}
C.-T.~Ma, \emph{Negative junction logarithms in scalar multipartite entanglement},  \href{https://arxiv.org/abs/2611.04220}{{\ttfamily 2611.04220}}.

\bibitem{GaddeHarperKrishna2025}
A.~Gadde, J.~Harper and V.~Krishna, \emph{{Multi-invariants and bulk replica symmetry}}, \href{https://doi.org/10.1007/JHEP06(2025)116}{\emph{JHEP} {\bfseries 06} (2025) 116} [\href{https://arxiv.org/abs/2411.00935}{{\ttfamily 2411.00935}}].

\bibitem{IizukaMiyata2026}
N.~Iizuka and A.~Miyata, \emph{{The junction law for multipartite entanglement in confining holographic backgrounds}}, \href{https://doi.org/10.1007/JHEP08(2026)060}{\emph{JHEP} {\bfseries 08} (2026) 060} [\href{https://arxiv.org/abs/2604.10583}{{\ttfamily 2604.10583}}].

\end{thebibliography}\endgroup
